\documentclass[aps,prl,10pt,twocolumn,notitlepage,amsfonts,amssymb,amsmath,floatfix,raggedbottom,superscriptaddress]{revtex4-2}
\usepackage{amsmath,times}
\usepackage{graphicx}
\usepackage[caption=false]{subfig}
\usepackage[colorlinks=true,linkcolor=blue,anchorcolor=red,citecolor=blue,urlcolor=blue]{hyperref}
\usepackage{cleveref}
\usepackage{physics}

\newcommand{\kv}{\mathbf k}
\newcommand{\p}{\mathbf p}
\newcommand{\q}{\mathbf q}
\newcommand{\Q}{\mathbf Q}

\begin{document}

\title{Sublattice interference and charge-\texorpdfstring{$6e$}{6e} order in kagome superconductors}
 \author{Pengyi Chen}
 \affiliation{Hefei National Research Center for Physical Sciences at the Microscale and School of Physical Sciences, University 
   of Science and Technology of China, Hefei, Anhui 230026, China}
 \affiliation{Shanghai Research Center for Quantum Science and CAS Center for Excellence in Quantum Information and Quantum Physics, 
 University of Science and Technology of China, Shanghai 201315, China}
 \affiliation{Hefei National Laboratory, University of
  Science and Technology of China, Hefei 230088, China}

 \author{Kaichao Zhang}
 \affiliation{Hefei National Research Center for Physical Sciences at the Microscale and School of Physical Sciences, University 
   of Science and Technology of China, Hefei, Anhui 230026, China}
 \affiliation{Shanghai Research Center for Quantum Science and CAS Center for Excellence in Quantum Information and Quantum Physics, 
 University of Science and Technology of China, Shanghai 201315, China}
 \affiliation{Hefei National Laboratory, University of
  Science and Technology of China, Hefei 230088, China}

 \author{Junru Wu}
 \affiliation{Hefei National Research Center for Physical Sciences at the Microscale and School of Physical Sciences, University 
   of Science and Technology of China, Hefei, Anhui 230026, China}
 \affiliation{Shanghai Research Center for Quantum Science and CAS Center for Excellence in Quantum Information and Quantum Physics, 
 University of Science and Technology of China, Shanghai 201315, China}
 \affiliation{Hefei National Laboratory, University of
  Science and Technology of China, Hefei 230088, China}

 \author{Lin Sun}
 \affiliation{Shanghai Research Center for Quantum Science and CAS Center for Excellence in Quantum Information and Quantum Physics, 
 University of Science and Technology of China, Shanghai 201315, China}
 \affiliation{Hefei National Laboratory, University of
  Science and Technology of China, Hefei 230088, China}

 \author{Chuping Li}
 \affiliation{Hefei National Research Center for Physical Sciences at the Microscale and School of Physical Sciences, University 
   of Science and Technology of China, Hefei, Anhui 230026, China}
 \affiliation{Shanghai Research Center for Quantum Science and CAS Center for Excellence in Quantum Information and Quantum Physics, 
 University of Science and Technology of China, Shanghai 201315, China}
 \affiliation{Hefei National Laboratory, University of
  Science and Technology of China, Hefei 230088, China}
 \author{Yuxuan Wu}
 \affiliation{Hefei National Research Center for Physical Sciences at the Microscale and School of Physical Sciences, University 
   of Science and Technology of China, Hefei, Anhui 230026, China}
 \affiliation{Shanghai Research Center for Quantum Science and CAS Center for Excellence in Quantum Information and Quantum Physics, 
 University of Science and Technology of China, Shanghai 201315, China}
 \affiliation{Hefei National Laboratory, University of
  Science and Technology of China, Hefei 230088, China}

 \author{Dingli Yuan}
 \affiliation{Hefei National Research Center for Physical Sciences at the Microscale and School of Physical Sciences, University 
   of Science and Technology of China, Hefei, Anhui 230026, China}
 \affiliation{Shanghai Research Center for Quantum Science and CAS Center for Excellence in Quantum Information and Quantum Physics, 
 University of Science and Technology of China, Shanghai 201315, China}
 \affiliation{Hefei National Laboratory, University of
  Science and Technology of China, Hefei 230088, China}

 \author{Zhiqiang Wang}
 \affiliation{Hefei National Research Center for Physical Sciences at the Microscale and School of Physical Sciences, University
   of Science and Technology of China, Hefei, Anhui 230026, China}
 \affiliation{Shanghai Research Center for Quantum Science and CAS Center for Excellence in Quantum Information and Quantum Physics,
 University of Science and Technology of China, Shanghai 201315, China}
 \affiliation{Hefei National Laboratory, University of
  Science and Technology of China, Hefei 230088, China}

 \author{Qijin Chen}
 \email[Corresponding author: ]{qjc@ustc.edu.cn}
 \affiliation{Hefei National Research Center for Physical Sciences at the Microscale and School of Physical Sciences, University 
   of Science and Technology of China, Hefei, Anhui 230026, China}
 \affiliation{Shanghai Research Center for Quantum Science and CAS Center for Excellence in Quantum Information and Quantum Physics, 
 University of Science and Technology of China, Shanghai 201315, China}
 \affiliation{Hefei National Laboratory, University of
  Science and Technology of China, Hefei 230088, China}

\begin{abstract}
Recent experiments on kagome superconductors have revealed signatures of charge-$6e$ superconductivity, whose microscopic origin remains under debate.
Here we show that sublattice interference plays a dual role in the formation of chiral pair-density-wave (PDW) order.
It favors pairing at the three M points of the kagome lattice and strongly suppresses the bare relative-phase coupling between the PDW components.
The cubic coupling between loop-current (LC) modes and the PDW components, however, survives this suppression.
Consequently, even a weak LC interaction can reverse the sign of the relative-phase coupling and favor a chiral triple-$Q$ PDW over its real counterpart.
To investigate the thermal melting of the chiral PDW, we propose an effective model consisting of three coupled generalized XY models.
Our Monte Carlo simulations reveal a vestigial charge-$6e$ phase.
We further show that a weak frustrated intercomponent coupling can turn the continuous three-state Potts transition between the charge-$2e$ and charge-$6e$ phases into a first-order transition.
Our results provide a possible explanation for the charge-$6e$ flux quantization observed in kagome superconductors.
\end{abstract}

\maketitle

\section{Introduction}
A pair-density wave is a superconducting state in which the order parameter carries a nonzero momentum and averages to zero
in space~\cite{Himeda_striped_2002,berg_striped_2007,Li_LBCO_2007,Agterberg_dislocation_2008,berg_charge-4e_2009,berg_striped_2009,Edkins_2019,Hamidian_SJTM_2016,Agterberg_PDW_2020}.
The thermal melting of a PDW state can give rise to various novel phases, including charge-density-wave (CDW) and higher-charge superconducting phases.
\par Although there have been many theoretical proposals for higher-charge superconducting phases~\cite{berg_charge-4e_2009,Agterberg_charge6_2011,Fernandes_TB_2021,Jian_nematic_2021,Liu_TB_2023,Hecker_cascade_2023}, 
direct experimental observations are still limited. Recently, the kagome compounds $A$V$_3$Sb$_5$~\cite{Ortiz-1,Ortiz-2,Ortiz-3} have
received considerable attention as an excellent platform for studying intertwined orders. Notably, magnetotransport measurements
 in CsV$_3$Sb$_5$ have observed multi-charge flux quantization~\cite{Ge_flux_2024} above the charge-$2e$ ordering temperature.
In CsV$_3$Sb$_5$, a three-directional charge order with period $2a_0$ appears well above the superconducting transition~\cite{zhao_cascade_2021}.
At low temperatures, experiments on $A$V$_3$Sb$_5$ have reported evidence for a $2a_0\times 2a_0$ PDW~\cite{Yan_2024,song_switchable2x2pair_2025,yan_2*2pdw_2025}.
A PDW with a different period, $4a_0/3$, has also been reported in CsV$_3$Sb$_5$~\cite{chen_roton_2021}.
These observations raise the possibility that a higher-charge superconducting phase emerges as the PDW melts.
\par Several theoretical studies have explored the interplay of charge order, PDW order, and higher-charge superconductivity~\cite{zhou_chern_2022,Dong_LC_2023,Yao_self_2025,wang_roton_2025,Lin_kagome6e_2025}.
Lin et al.~\cite{Lin_kagome6e_2025} described low-energy phase fluctuations using an antiferromagnetic $J_1$--$J_2$ XY model on an emergent kagome lattice.
In the theory of Wang et al.~\cite{wang_roton_2025}, charge-$6e$ bound states with a long coherence length can account for the observed $h/6e$ oscillations even in the absence of a charge-$6e$ condensate.
Their model assumes pre-existing loop-current (LC) order that breaks time-reversal symmetry.
Whether the high-temperature CDW state breaks this symmetry remains under experimental debate~\cite{Mielke_2022,Wu_twofold_2022,Xu_2022,Farhang_2023,PhysRevLett.131.016901}.
We start from a time-reversal-invariant microscopic model and propose an effective theory that supports charge-$6e$ quasi-long-range order (QLRO).
In ring device s1, Ge et al.~\cite{Ge_flux_2024} measured $T_c^{\text{onset}}\simeq 3.9\,\mathrm{K}$ and $T_c^{\text{zero}}\simeq 1.1\,\mathrm{K}$.
This broad fluctuation regime motivates the inclusion of higher-order Ginzburg-Landau terms near $T_c^{\text{zero}}$.
\par We first show how sublattice interference favors pairing at the three M points in a single-orbital tight-binding model.
Mean-field calculations reveal that weak loop currents can favor a chiral triple-$Q$ PDW.
We derive a Ginzburg-Landau theory to elucidate how loop-current fluctuations reverse the sign of the relative-phase coupling.
Motivated by the negative sixth-order pairing term, we introduce an effective model of three coupled generalized XY systems and investigate its phase diagram using Monte Carlo simulations.

\section{Results}

\subsection{Microscopic Model}
\begin{figure}[t]
\centering
\includegraphics[width=\linewidth]{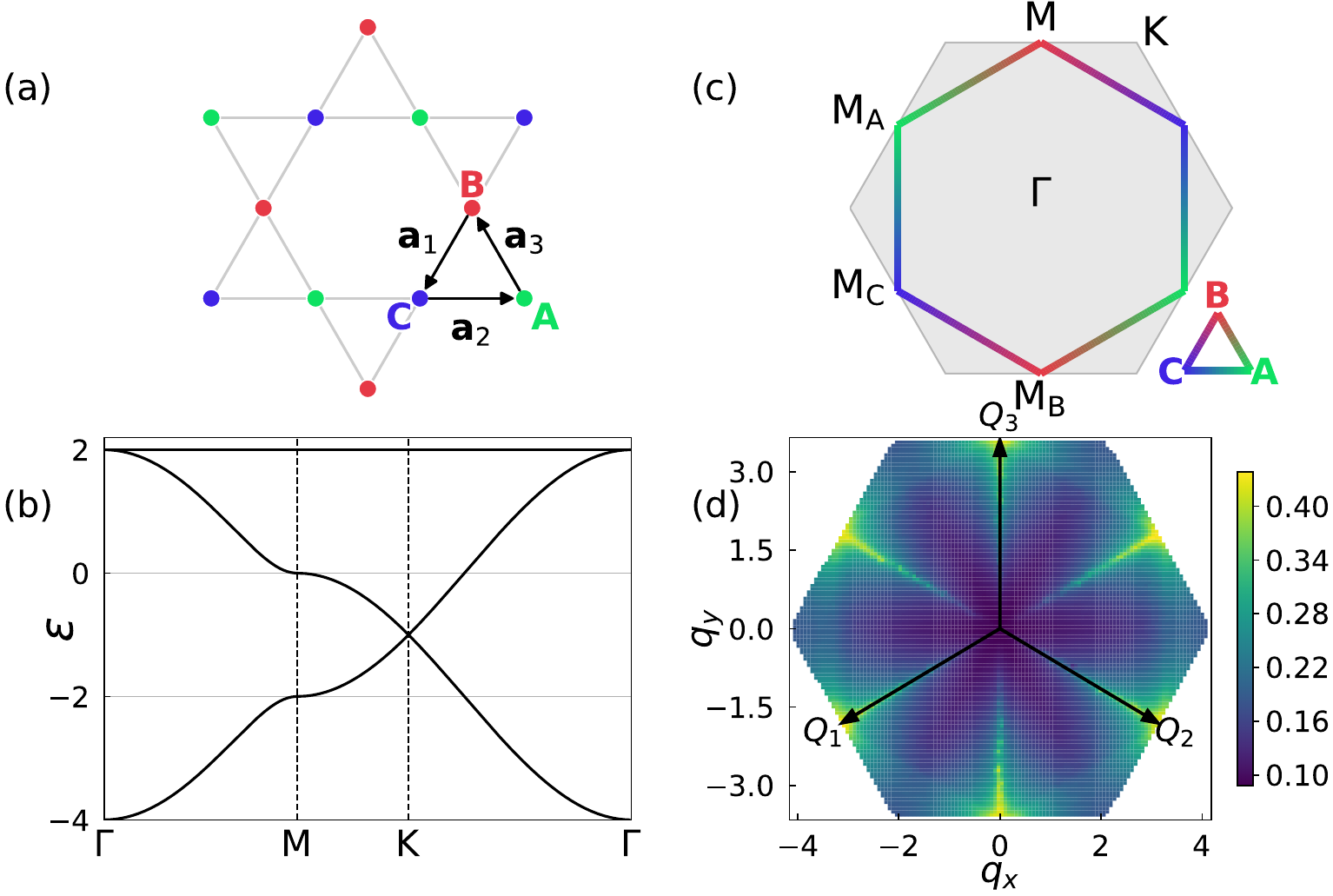}
\caption{
(a) Kagome lattice structure in real space. The $A$, $B$, and $C$ atoms form a unit cell. (b) Energy dispersion along a high-symmetry path.
(c) Brillouin zone and sublattice weights on the $\mu=0$ Fermi surface. (d) Largest spin-singlet eigenvalue of
$\chi(\q)$ in the odd form-factor channel $\phi_o$ at $T=0.001t$.}
\label{fig:lattice}
\end{figure}

We consider a single-orbital model on the kagome lattice,
\begin{equation*}
    H=H_0+H_1+H_{\mathrm{LC}},
\end{equation*}
with nearest-neighbor attraction and a loop-current interaction.
The tight-binding Hamiltonian is
\begin{equation}
    H_0=-t\sum_{\langle ij\rangle\sigma} (c^{\dag}_{i\sigma}c_{j\sigma}+\mathrm{h.c.})-\mu\sum_{i\sigma}n_{i\sigma},
\end{equation}
where $c_{i\sigma}$ annihilates an electron with spin $\sigma$ on kagome site $i$
and $\langle ij\rangle$ counts each nearest-neighbor bond once.
We set the Bravais lattice constant $a_0=1$. The nearest-neighbor bond vectors in Fig.~\ref{fig:lattice}(a) are
$\mathbf a_1=(-\frac{1}{4},-\frac{\sqrt{3}}{4})$, $\mathbf a_2=(\frac{1}{2},0)$,
and $\mathbf a_3=(-\frac{1}{4},\frac{\sqrt{3}}{4})$.
We choose $2\mathbf a_2$ and $2\mathbf a_3$ as primitive translation vectors.
\par Measured from the center of the $ABC$ triangle, the
three sublattice positions are
\begin{equation*}
 \begin{aligned}
 \mathbf r_A&=(\mathbf a_2-\mathbf a_3)/3,\\
 \mathbf r_B&=(\mathbf a_3-\mathbf a_1)/3,\\
 \mathbf r_C&=(\mathbf a_1-\mathbf a_2)/3.
 \end{aligned}
\end{equation*}
In the $(A,B,C)$ basis, the kinetic part of the Hamiltonian is
 \begin{equation}
 h(\kv)=-2t\begin{pmatrix}
  0 & \cos k_3 & \cos k_2\\
  \cos k_3 & 0 & \cos k_1\\
  \cos k_2 & \cos k_1 & 0
 \end{pmatrix},
 \end{equation}
  where $k_i=\kv \cdot \mathbf a_i$. Diagonalizing $h(\kv)$ yields the three Bloch bands. We denote
  the eigenstate as $u_n(\kv)=(u_{nA}(\kv),u_{nB}(\kv),u_{nC}(\kv))$.
  \par The upper and lower van Hove singularities lie at $\mu=0$ and $\mu=-2t$, respectively [Fig.~\ref{fig:lattice}(b)]. In this work we focus on the
 upper van Hove filling. At $\mu=0$, the Bloch wave function has an important feature known as ``sublattice interference''~\cite{Kiesel_sublattice_2012,Wu_RPA_2021,Wu_sublattice_2023}: the wave function at an
 M point has support on only one sublattice. As we will see in the next section, this feature plays a crucial role in the formation of a PDW state.

We take an attractive spin-singlet interaction on nearest-neighbor bonds~\cite{Yao_self_2025},
\begin{equation}
    H_1=-\frac{g}{2}\sum_{\langle ij\rangle}h_{ij}^\dagger h_{ij},
    \label{eq:singlet}
\end{equation}
where $g>0$ and $h_{ij}^\dagger\equiv
(c_{i\uparrow}^\dagger c_{j\downarrow}^\dagger
-c_{i\downarrow}^\dagger c_{j\uparrow}^\dagger)/\sqrt{2}$
creates a normalized spin singlet.
\par To allow for spontaneous loop currents, we introduce a local
interaction with $V_L>0$,
\begin{equation*}
    H_{\mathrm{LC}}=-\frac{V_L}{4}
    \sum_{\mathbf R}\sum_{a=1}^3
    \bigl[\,\mathopen{:}\hat I_a(\mathbf R)^2+\hat I'_a(\mathbf R)^2\mathclose{:}\,\bigr].
\end{equation*}
The colons denote normal ordering with respect to the fermion
vacuum. This leaves a purely four-fermion interaction.
For $AB$ bonds, the current differences centered on $A$ and $B$
in cell $\mathbf R$ are
\begin{align*}
    \hat I_1(\mathbf R)&=\mathrm i\sum_\sigma
    \big[c^\dagger_{\mathbf R,A\sigma}
    (c_{\mathbf R,B\sigma}-c_{\mathbf R-2\mathbf a_3,B\sigma})
    -\mathrm{h.c.}\big],\\
    \hat I'_1(\mathbf R)&=\mathrm i\sum_\sigma
    \big[c^\dagger_{\mathbf R,B\sigma}
    (c_{\mathbf R,A\sigma}-c_{\mathbf R+2\mathbf a_3,A\sigma})
    -\mathrm{h.c.}\big].
\end{align*}
The $BC$ and $CA$ operators follow by cyclic permutation of
$(A,B,C)$ and $(\mathbf a_3,\mathbf a_1,\mathbf a_2)$.
Mirror reflections interchange the two normal-ordered current
squares, while sixfold rotations permute the three bond directions.
Since all six terms enter with equal weight, $H_{\mathrm{LC}}$
preserves the full $C_{6v}$ symmetry of the kagome lattice. 
Each current changes sign under time reversal. Thus the square makes 
$H_{\mathrm{LC}}$ time reversal invariant.

\subsection{Pair Susceptibility Analysis}
We first examine the pairing response of the free normal state.
In momentum space we work per primitive cell. Sums over electron
momenta are normalized by the number of primitive cells, while the
sum over pair momenta counts each mode once. Summing the two
opposite bond displacements in Eq.~\eqref{eq:singlet} gives
\begin{align}
 H_1={}&-\frac{g}{2}\sum_{\kv\kv'\q\mu}
 \cos[(\kv-\kv')\cdot\mathbf r_\mu] B^\dagger_\mu(\kv,\q)\nonumber\\
 &\quad\times\big[B_\mu(\kv',\q)+B_{\bar\mu}(\q-\kv',\q)\big],
 \label{eq:bondpair}
\end{align}
where $\mu=(\mu_1,\mu_2)$ runs over $(AB,BA,BC,CB,CA,AC)$
and $\bar\mu=(\mu_2,\mu_1)$ denotes the reversed bond.
We write $\mathbf r_\mu=\mathbf r_{\mu_1}-\mathbf r_{\mu_2}$
(e.g., $\mathbf r_{AB}=-\mathbf a_3$) and $B^\dagger_\mu(\kv,\q)\equiv
c^\dagger_{\kv\mu_1\uparrow}c^\dagger_{\q-\kv\mu_2\downarrow}$.
The plus sign follows from reordering the fermion operators
so that the spin-up creation operator comes first.
We separate the interaction into two channels:
\begin{align*}
\cos[(\kv-\kv')\cdot \mathbf r_\mu]
={}&\phi_e^\mu(\kv-\q/2)\phi_e^{\mu*}(\kv'-\q/2)\\
&+\phi_o^\mu(\kv-\q/2)\phi_o^{\mu*}(\kv'-\q/2),
\end{align*}
where $\phi_e^\mu(\kv)\equiv \cos(\kv\cdot\mathbf r_\mu),\ \phi_o^\mu(\kv)\equiv i\ \sin(\kv\cdot\mathbf r_\mu)$. 
$\phi_e$ is even under $\kv \rightarrow -\kv$, whereas $\phi_o$ is odd.
Both form factors are invariant under simultaneous reversal of the relative momentum and exchange of the sublattice indices.
Thus the singlet interaction selects the symmetric combination
of the two bond orientations in each channel.
\par With $K=(i\omega_n,\kv)$ and $\sum_K\equiv T\sum_n\sum_\kv$,
the zero-frequency pair susceptibility in the directed bond basis is
\begin{align*}
\chi^{\mu\nu}(\q)={}&\sum_K\phi^{\mu_1\mu_2}(\kv-\q/2)\phi^{*\nu_1\nu_2}(\kv-\q/2)\\
&\times\mathcal{G}_{\mu_1\nu_1}(K)\mathcal{G}_{\mu_2\nu_2}(Q-K),
\end{align*}
where the ``o/e'' label is omitted. For Fig.~\ref{fig:lattice}(d)
we use all three bands and diagonalize $\chi(\q)$ in the
singlet basis of Eq.~\eqref{eq:singletmodes}. To illustrate
the role of sublattice interference, we project $\mathcal G$ onto
the upper dispersive band and obtain
\begin{align}
    \chi^{\mu\nu}(\q)
    \simeq& \sum_\kv \frac{1-f(\epsilon_\kv)-f(\epsilon_{\q-\kv})}{\epsilon_{\kv}+\epsilon_{\q-\kv}}\nonumber\\
    &\times u_{\mu_1}(\kv)u^*_{\nu_1}(\kv)u_{\mu_2}(\q-\kv)u^*_{\nu_2}(\q-\kv)\nonumber\\
    &\times \phi^{\mu}(\kv-\frac{\q}{2})\phi^{*\nu}(\kv-\frac{\q}{2}),
    \label{eq:chi_projected}
\end{align}
where $\epsilon_\kv$ and $u(\kv)$ are the energy and Bloch wave
function of this band, respectively.
\par The pairing instability occurs at the wave vector $\q$ for which the largest eigenvalue is maximal. At $\mu=0$, the electrons near the Fermi surface
are concentrated at the M points. We consider the quantity $u_{\mu_1}(\kv)u_{\mu_2}(\q-\kv)$. Because the 
pairing occurs between nearest neighbors, $\mu_1 \neq \mu_2$. If $\q=0$, then sublattice interference makes this quantity vanish at the M
points. The best way to take advantage of sublattice interference is to make $\kv$ and $\q-\kv$ lie at two different M points,
so that $u_{\mu_1}(\kv)$ and $u_{\mu_2}(\q-\kv)$ are both nonzero~\cite{Lamponen_PDW_2025}. For instance, if $\kv=-\mathbf M_A,\ \q=\mathbf M_B$, then $u_A(\kv)u_C(\q-\kv)=1$.
\par In the $\phi_o$ channel, the largest singlet eigenvalue of the pair
susceptibility peaks at the three symmetry-related M points
[Fig.~\ref{fig:lattice}(d)],
\begin{align*}
    \Q_1&=\pi(-1,-1/\sqrt{3}),\qquad
    \Q_2=\pi(1,-1/\sqrt{3}),\\
    \Q_3&=-\Q_1-\Q_2.
\end{align*}
At each $\Q_i$, sublattice interference selects a single bond
type to leading logarithmic order. The corresponding normalized
spin-singlet eigenvectors are
\begin{align}
  \Gamma_1=&\frac{1}{\sqrt{2}}(1,1,0,0,0,0)\nonumber\\
  \Gamma_2=&\frac{1}{\sqrt{2}}(0,0,1,1,0,0)\nonumber\\
  \Gamma_3=&\frac{1}{\sqrt{2}}(0,0,0,0,1,1).
  \label{eq:singletmodes}
\end{align}

\par Having identified the three pairing momenta, we now consider
the loop-current modes that couple to the relative phases of the
PDW components. Let $\Delta_i$ denote the complex PDW amplitude
at $\Q_i$. For each cyclic permutation $(a,b,c)$ of $(1,2,3)$,
the product $\Delta_b^*\Delta_c$ carries momentum $\Q_c-\Q_b$.
Momentum conservation therefore allows it to couple linearly to
a loop-current mode at $\Q_b-\Q_c=\Q_a+2\Q_b$ (see Methods). Since $2\Q_b$
is a reciprocal lattice vector, we retain the current modes
$\langle\hat I_a(\mathbf R)\rangle\propto\cos(\Q_a\cdot\mathbf R)$.
Sublattice interference at the upper van Hove filling further
motivates this choice. For example, the $AB$ current connects
the sublattice-polarized states at $\mathbf M_A$ and $\mathbf M_B$,
whose momentum difference is equivalent to $\Q_1$.

\subsection{Mean-field Selection of the Chiral Triple-\texorpdfstring{$Q$}{Q} State}
To examine which PDW components condense
and how their phases lock, we compare the zero-temperature grand
potentials of candidate PDW states at the upper van Hove filling
(see Methods). At $g=4t$ and $V_L=0$, both the real triple-$Q$ state
$\Delta(1,1,1)$ and the chiral triple-$Q$ state
$\Delta(1,\omega,\omega^2)$, with $\omega=e^{2\pi i/3}$, lie below
the single-$Q$ state $\Delta(1,0,0)$. Of the two triple-$Q$ states,
the real state has a slightly lower grand potential.

\begin{figure}[t]
\centering
\includegraphics[width=\linewidth]{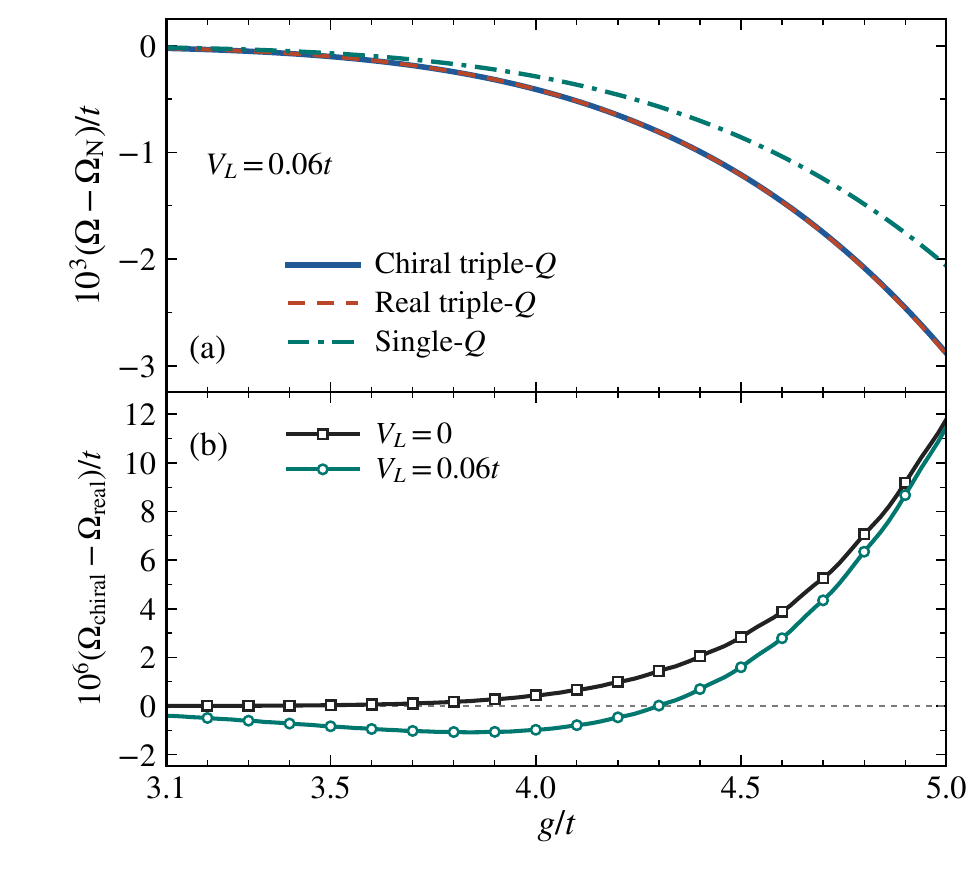}
\caption{Mean-field grand potentials per primitive cell at $T=\mu=0$.
(a) Single-$Q$, real triple-$Q$, and chiral triple-$Q$ states relative
to the unpaired state at $V_L=0.06t$.
(b) Grand-potential difference between the two triple-$Q$ states
with and without the loop-current interaction. Negative values favor
the chiral state. Both panels cover $3.1\leq g/t\leq 5$.}
\label{fig:MF}
\end{figure}

\par We now allow the loop currents to develop self-consistently
in all three states. At $V_L=0.06t$, both triple-$Q$ states have lower grand
potentials than the single-$Q$ state throughout the range shown
in Fig.~\ref{fig:MF}(a). The two triple-$Q$ curves nearly coincide
on this scale.
Their difference, shown in Fig.~\ref{fig:MF}(b), resolves the phase
selection. At $g=4t$, for example,
$(\Omega_{\mathrm{chiral}}-\Omega_{\mathrm{real}})/t$ changes from
$+4.4\times10^{-7}$ at $V_L=0$ to $-9.8\times10^{-7}$ at $V_L=0.06t$.
Our calculations thus reproduce the qualitative finding of
Wang et al.~\cite{wang_roton_2025} that even weak loop currents
can favor chiral pairing.
At fixed $V_L=0.06t$, the two branches cross near $g/t=4.30$,
above which the real state is again favored. Reversing both the
chirality and the loop currents leaves the energy unchanged.

\subsection{Ginzburg-Landau Theory}
To understand the phase selection in Fig.~\ref{fig:MF}, we expand
the free energy about the symmetric normal state, where both the
PDW and loop-current fields vanish. A Hubbard-Stratonovich
transformation introduces one complex pairing field $b_i$ for
each singlet mode $\Gamma_i$ in Eq.~\eqref{eq:singletmodes}
and real loop-current fields $L_a$ (see Methods).
In the directed-bond basis, $b_\mu=\sum_i\Gamma_i^\mu b_i$.
Near each M point $\Q_i$, we retain the leading pairing mode
$b_i(\Q_i+\q)=\Delta_i(\q)$ and write
\begin{equation}
 \begin{aligned}
 b_\mu(\Q_i+\q)&=\Delta_i(\q)\Gamma_i^\mu,\\
 L_a(\Q_a+\q)&=L_a(\q),
 \end{aligned}
 \label{eq:GLmodes}
\end{equation}
where $\q$ is a small momentum measured from the respective M point.
The inverse Fourier transform of the pairing field gives
\begin{equation*}
 b_\mu(\mathbf R)\simeq\sum_i
 e^{i\Q_i\cdot\mathbf R}\Gamma_i^\mu\Delta_i(\mathbf R).
\end{equation*}
Here $\mathbf R$ labels the kagome unit cells, which form a
triangular Bravais lattice. Each cell carries three slowly varying
PDW envelopes $\Delta_i(\mathbf R)$, with bond patterns fixed by
$\Gamma_i^\mu$.
Since $2\Q_a$ is a reciprocal lattice vector, the reality of the
loop-current field implies $L_a(-\q)=L_a^*(\q)$ for its slowly
varying envelope.
We use $t=k_B=1$ when quoting Ginzburg-Landau coefficients.

\par Treating the complex $\Delta_i$ and real $L_a$ as independent
fields, we write the local free energy as
$F=F_\Delta+F_L+F_{\mathrm{LC\text{-}PDW}}$.
The pairing contribution is
\begin{align}
 F_\Delta={}&-\alpha\sum_i|\Delta_i|^2
 +\frac{\beta_1^{(0)}}{4}\sum_i|\Delta_i|^4\nonumber\\
 &+\frac{\beta_2^{(0)}}{4}\sum_{i\ne j}|\Delta_i|^2|\Delta_j|^2
 \nonumber\\
 &+\frac{\beta_3^{(0)}}{4}\sum_{\mathrm{cyc}}
 (\Delta_b^2\Delta_c^{*2}+\mathrm{c.c.})
 +F_6^{(0)}+\cdots .
 \label{eq:GLpair}
\end{align}
The superscript $(0)$ denotes the pairing contribution at $L_a=0$,
and the cyclic sum runs over $(a,b,c)=(1,2,3)$ and its cyclic
permutations.

\par Sublattice interference makes the bare relative-phase coupling
$\beta_3^{(0)}$ much smaller than $\beta_1^{(0)}$ and $\beta_2^{(0)}$.
At each M point, the Bloch state resides on a single sublattice.
In this limit, each electron propagator must connect identical
sublattices.
For $|\Delta_1|^2|\Delta_2|^2$, one $AB$ pair and one $BC$ pair
are created and annihilated, so all labels can be matched.
For $\Delta_1^2\Delta_2^{*2}$, two $AB$ pairs are created but
two $BC$ pairs are annihilated. Neither $BC$ pair contains an
$A$ site, so both $A$ labels are left unmatched. This process
requires sublattice mixing away from the M points.
We find a small negative $\beta_3^{(0)}$, which favors relative
phases of $0$ or $\pi$. See Methods for details.

\par Loop currents couple the PDW components already at third
order. To leading order in the current fields,
\begin{align}
 F_L&=\frac{r_L}{2}\sum_a L_a^2,\nonumber\\
 F_{\mathrm{LC\text{-}PDW}}&=\gamma\sum_{\mathrm{cyc}}
 L_a\,\mathrm{Im}(\Delta_b^*\Delta_c).
 \label{eq:GLlc}
\end{align}
\par In the presence of pre-existing loop-current order, one should
expand about the ordered saddle point and integrate out the
massive fluctuations around it. Here we focus on the simpler
case where loop currents have not yet condensed, with $r_L>0$.
Integrating out the Gaussian fields in Eq.~\eqref{eq:GLlc} gives
\begin{equation}
 \delta F_4=-\frac{\gamma^2}{2r_L}\sum_{\mathrm{cyc}}
 \big[\mathrm{Im}(\Delta_b^*\Delta_c)\big]^2 .
 \label{eq:GLshift}
\end{equation}
This correction lowers the energy of the chiral triple-$Q$ state
and vanishes for the real state. The effective
relative-phase coupling becomes
$\beta_3=\beta_3^{(0)}+\gamma^2/(2r_L)$.
The cubic LC--PDW coupling has the same form as that in
Ref.~\cite{Feng_SO3_2026}. Here, integrating out the loop-current
fluctuations generates a frustrated relative-phase interaction
between the PDW components.
The correction in Eq.~\eqref{eq:GLshift} also lowers $\beta_2$ by
$\gamma^2/(2r_L)$ and leaves $\beta_1$ unchanged.
The LC--PDW coupling $\gamma$ survives in the sublattice-diagonal
limit. For example, the $AB$
current vertex and the $BC$ and $CA$ pairing vertices form a
closed triangle in which each propagator remains diagonal in
sublattice space. The allowed sublattice combinations are listed
in Methods. The current-induced correction can therefore
outweigh the small negative $\beta_3^{(0)}$.
At $V_L=0.06$ and the onset temperature
of ring device s1 ($3.9\,\mathrm K$), the correction reverses the
sign of the phase coupling, from $\beta_3^{(0)}=-0.0113$
to $\beta_3=+0.397$. The hierarchy is then
$\beta_1\sim\beta_2\gg\beta_3>0$.

\par For equal amplitudes, the positive $\beta_3$ favors the
chiral triple-$Q$ state over the real one. Whether all three
components condense depends also on the density couplings.
Near onset, the quartic terms favor a single-$Q$ state since
$\beta_2-\beta_1\gg\beta_3>0$. Deep in the paired state,
determining the amplitudes requires going beyond the
small-amplitude expansion. Motivated by the zero-temperature
comparison in Fig.~\ref{fig:MF} and the observed
$2a_0\times2a_0$ modulation, we take the chiral triple-$Q$ PDW as
the parent state.

\par In ring device s1 of Ref.~\cite{Ge_flux_2024},
$T_c^{\mathrm{onset}}\simeq
3.5\,T_c^{\mathrm{zero}}$. Near $T_c^{\mathrm{zero}}$,
$|\Delta_i|/T$ can become large enough for sixth- and higher-order
terms to contribute appreciably (see Methods).
In particular, the sixth-order term with $\zeta_1^{(0)}<0$
can be written as $(\zeta_1^{(0)}/12)\sum_a|\psi_a|^2$ in terms
of the composite charge-$6e$ field $\psi_a\equiv\Delta_a^3$.
Since $3\Q_a$ is equivalent to $\Q_a$ modulo a reciprocal lattice
vector, $\psi_a$ carries momentum $\Q_a$ on the original lattice
and zero momentum in the $2a_0\times2a_0$ supercell.
This local term depends only on $|\psi_a|$.

\par For $r_L>0$, eliminating the loop currents gives the local
free energy through eighth order in $\Delta_i=|\Delta_i|e^{i\theta_i}$:
\begin{equation*}
 \begin{aligned}
 F_{\mathrm{eff}}={}&-\alpha\sum_i|\Delta_i|^2
 +\frac{\beta_1}{4}\sum_i|\Delta_i|^4\\
 &+\frac12\sum_{i<j}|\Delta_i|^2|\Delta_j|^2
 \big[\beta_2+\beta_3\cos 2(\theta_i-\theta_j)\big]\\
 &+F_6+F_8 .
 \end{aligned}
\end{equation*}
The quartic coefficients and the higher-order contributions
$F_6$ and $F_8$ are derived in Methods.
Whether $\psi_a$ retains quasi-long-range order as the PDW melts
depends on spatial phase fluctuations.

\subsection{Effective Model}
We now propose an effective model for the low-temperature phase fluctuations of the PDW.
Near $T_c^{\mathrm{zero}}$, we neglect the gapped amplitude fluctuations.
Assuming equal amplitudes for the three PDW components, we write
$\Delta_a(R)=|\Delta|e^{i\theta_R^a}$ at each site $R$ of the
triangular lattice. We refer to the component index $a$ as the
``color.'' A local shift of $\theta_R^a$ by $2\pi/3$ changes
$\Delta_a(R)$ but leaves $\psi_a(R)=|\Delta|^3e^{i3\theta_R^a}$
unchanged. To describe the spatial correlations of both fields,
we include the first and third harmonics of the phase difference
between neighboring sites. Together with the relative-phase
coupling from $\beta_3$, these terms give the phase-only Hamiltonian
\begin{align}
H_{\mathrm{eff}}={}&-J_1\sum_{\langle R_1R_2\rangle a}\cos(\theta_{R_1}^a-\theta_{R_2}^a)\nonumber\\
&+J_2\sum_{R,a>b}\cos[2(\theta_R^a-\theta_R^b)]\nonumber\\
&-J_3\sum_{\langle R_1R_2\rangle a}\cos[3(\theta^a_{R_1}-\theta^a_{R_2})].
\label{eq:Heff}
\end{align}
The $J_1$ and $J_3$ terms describe the spatial-gradient energies
of $\Delta_a$ and $\psi_a$, respectively.
For equal amplitudes, the effective quartic term gives
$(\beta_3|\Delta|^4/2)\cos[2(\theta_R^a-\theta_R^b)]$ for each
pair of colors. This motivates a positive $J_2$, consistent with
the chiral state favored in Fig.~\ref{fig:MF} at $g=4t$ and
$V_L=0.06t$. We treat the low-temperature couplings as
phenomenological parameters.
The ground state of this model is straightforward: for each color, the phase $\theta$ is uniform across the lattice, while the phases of different colors are locked in the pattern 
$(0,\frac{2\pi}{3},\frac{4\pi}{3})$. The ground state has $U(1)\times Z_2\times Z_2\times Z_2$ degeneracy.
\par For $J_2=0$, the three colors decouple, so it suffices to study a single color.
The resulting model belongs to the generalized XY family~\cite{Lee_stringXY_1985,Korshunov_splitting_1985,Sluckin_spinchain_1988,carpenter_phase_1989,Park_nematic_2008,Samlodia_TRG_2024}.
Here the third harmonic selects the $q=3$ case~\cite{Poderoso_GenXY_2011}.
At small $J_3$, the system exhibits a single Berezinskii--Kosterlitz--Thouless (BKT) transition associated with the QLRO of
$e^{i\theta}$. For $J_3>J_{3c}$, the system undergoes two phase transitions.
As the temperature increases, the proliferation of domain walls melts the 
charge-$2e$ phase, and the system enters the charge-$6e$ phase. Upon further heating,
the system undergoes the BKT transition associated with the unbinding of $1/3$ fractional vortices. 
The phase transition between the charge-$2e$ and charge-$6e$ phases belongs to the 2D $q=3$ Potts model. This result
can be understood by expressing the composite charge-$6e$ field as $\psi\propto e^{i\Theta}$, where
$e^{i\Theta(\mathbf R)}=e^{i3\theta(\mathbf R)}$. For a given value of the composite phase $\Theta$, the original phase
therefore has three equivalent branches,
\begin{equation*}
    \theta_n(\mathbf R)=\frac{\Theta(\mathbf R)}{3}+\frac{2\pi n}{3},\qquad n=0,1,2.
\end{equation*}
Within a correlated region, the smooth field $\Theta(\mathbf R)$ varies only weakly and can be regarded as locally frozen.
The remaining local degree of freedom is then the discrete branch index $n$. The $J_1$ term assigns an energy cost to
domain walls separating regions with different values of $n$. Consequently, after coarse graining over the smooth spin-wave
fluctuations, the discrete domain-wall sector is described by an effective two-dimensional $q=3$ Potts model.
\par For $J_2>0$, we focus on the weak-coupling regime $J_2\ll J_1$.
The small effective $\beta_3$ motivates this choice. Since $J_1$
comes from a gradient term, we treat $J_2/J_1$ as a free parameter.
The shape of the phase diagram should be similar to the $J_2=0$ case. A finite $J_2$ locks the relative phases, reduces the
ground-state degeneracy from $U(1)\times U(1)\times U(1)$ to $U(1)\times Z_2\times Z_2\times Z_2$, and couples the three
otherwise independent Potts-like sectors. This coupling can change
the nature of the $q=3$ Potts transition, which we investigate numerically below.

\subsection{Numerical Results}
We simulate the effective model in Eq.~\eqref{eq:Heff} on a triangular lattice of linear size $L$ with periodic boundary conditions.
We combine Swendsen--Wang cluster updates~\cite{Swendsen_SW_1987,Wolff_SW_1989}
adapted from Ref.~\cite{Xiao_bilayerBKT_2025} with local Metropolis
updates~\cite{Metropolis} and replica exchange~\cite{Hukushima_replica_1996}.
\begin{figure}[t]
\centering
\includegraphics[width=\linewidth]{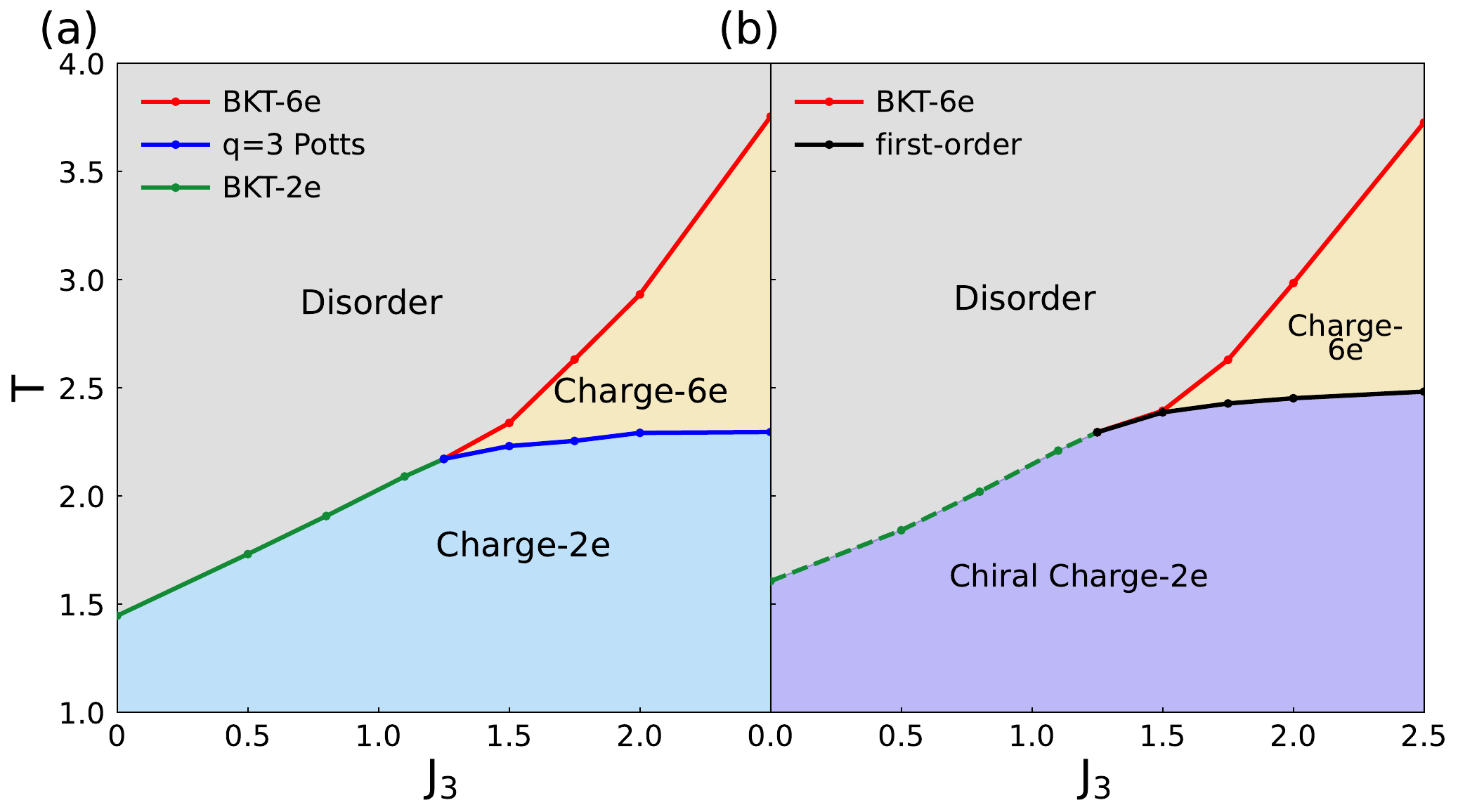}
\caption{
(a) Phase diagram at $J_1=1,\ J_2=0$. (b) Phase diagram at $J_1=1,\ J_2=0.2$.}
\label{fig:diagram}
\end{figure}

\begin{figure*}[t]
\centering
\includegraphics[width=\textwidth]{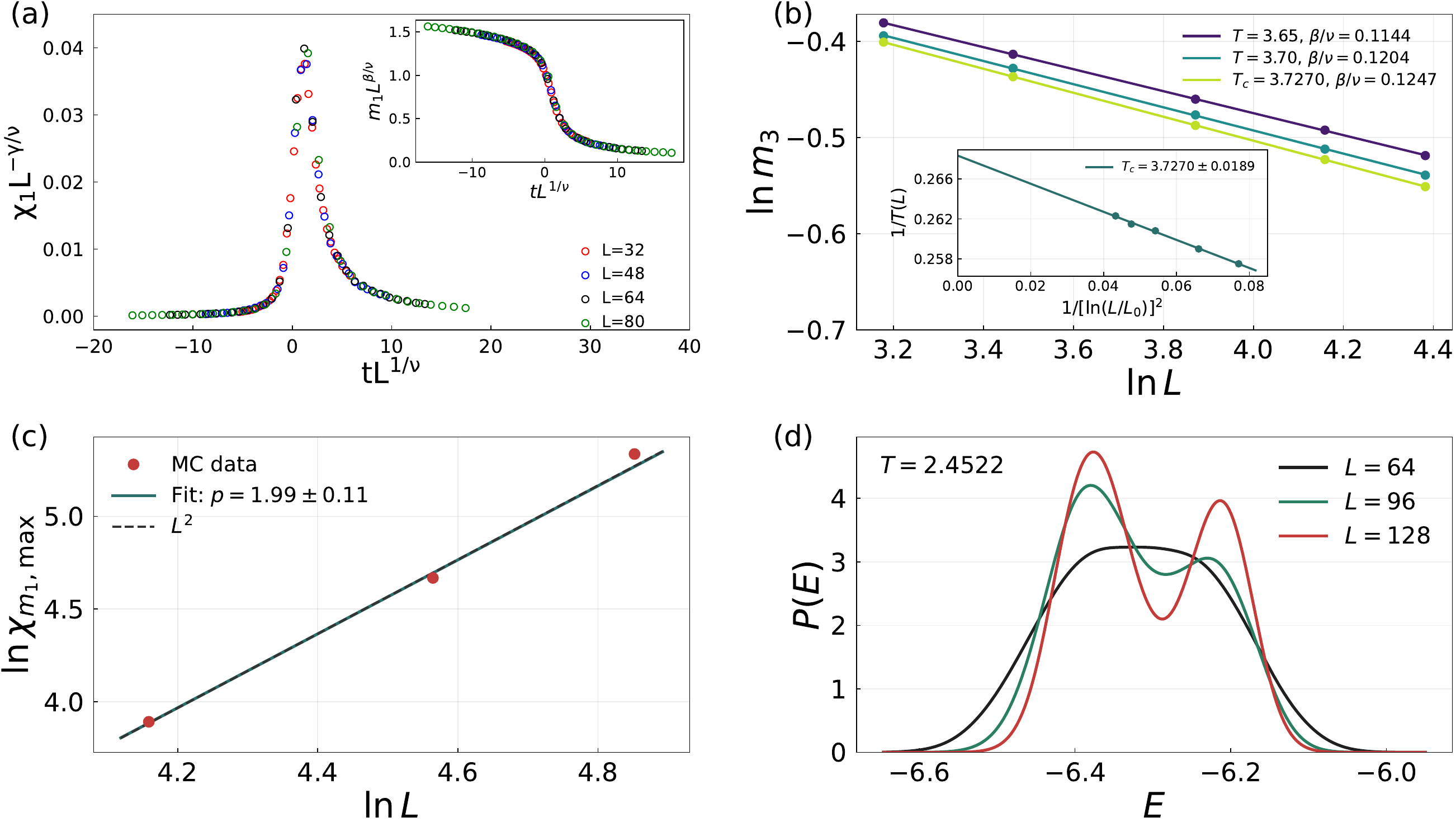}
\caption{
(a) FSS data collapse for $(J_1,J_2,J_3)=(1,0,2)$ using $T_c\simeq 2.292$,
estimated from the median of the six pairwise $U_1$ crossings.
(b) Scaling of $m_3$ for $L=24,32,48,64,80$ at $(J_1,J_2,J_3)=(1,0.2,2.5)$.
(c) Finite-size scaling of the charge-$2e$ susceptibility peak at $(J_1,J_2,J_3)=(1,0.2,2)$.
The fit $\chi_{m_1,\max}\propto L^p$ gives $p=1.99\pm0.11$.
(d) The energy distribution at $L=64,\ 96\ \text{and}\ 128$, with $(J_1,J_2,J_3)=(1,0.2,2)$ and $T=2.4522$. }
\label{fig:FSS}
\end{figure*}

\par In the configuration updates, we measure the following observables:
\par (a) Charge-$2e$ order parameter $m_1=L^{-2}|\sum_R\mathrm{e}^{i\theta^a_R}|$. Note that this term only involves a single color.
\par (b) Charge-$6e$ order parameter $m_3=L^{-2}|\sum_R\mathrm{e}^{i3\theta^a_R}|$.
\par (c) Chirality magnitude
\begin{equation*}
\begin{aligned}
\tau={}&\frac{2}{3\sqrt{3}L^2}\Bigl|\sum_R\bigl\{\sin[2(\theta^1_R-\theta^2_R)]\\
&+\sin[2(\theta^2_R-\theta^3_R)]+\sin[2(\theta^3_R-\theta^1_R)]\bigr\}\Bigr|.
\end{aligned}
\end{equation*}
\par (d) Binder cumulant $U_k=1-\frac{\langle m_k^4\rangle}{3\langle m_k^2\rangle^2}$, where $k=1,3$. 
\par (e) Susceptibility $\chi_{\mathcal O}=\frac{L^2}{T}(\langle\mathcal O^2\rangle-\langle\mathcal O\rangle^2)$, where $\mathcal O=m_1,\ m_3$, or $\tau$.
\par (f) Energy per phase variable $E=H_{\mathrm{eff}}/(3L^2)$, with three colors on each of the $L^2$ sites.
\par In the above definitions, $\langle \cdots \rangle$ denotes an average over sampled configurations. 
We use finite-size scaling of $U_k$ to identify the transition temperatures for second-order transitions.
\par We first simulate the $J_2=0$ case. The resulting phase diagram, shown in Fig.~\ref{fig:diagram}(a), is similar to that in Ref.~\cite{Poderoso_GenXY_2011}. 
When $J_3$ is small, the system only has one phase transition associated with the unbinding of charge-$2e$ vortices. When $J_3$ is larger than a
critical value, there are two phase transitions. We use finite-size scaling (FSS) to verify that the phase transition between the charge-$2e$ and
charge-$6e$ phases indeed belongs to the $q=3$ Potts model. The FSS data collapse is shown in Fig.~\ref{fig:FSS}(a). The data fall onto a universal curve
with critical exponents $\nu=5/6,\ \beta=1/9,\ \gamma=13/9$. Our result agrees with Ref.~\cite{Poderoso_GenXY_2011}, although our model is defined on a triangular 
lattice.

\par We then introduce a small positive $J_2$ to couple the three colors. The phase diagram for $J_1=1$ and $J_2=0.2$ is shown in Fig.~\ref{fig:diagram}(b). 
Because $J_2$ is small, the phase boundary changes only slightly.
The low-temperature phase exhibits both long-range chiral order and charge-$2e$ quasi-long-range order.
We refer to this phase as the chiral charge-$2e$ phase.
At the boundary between the charge-$6e$ and chiral charge-$2e$ phases, we find that
$\tau$ and $m_1$ undergo phase transitions at the same temperature. The peak of the charge-$2e$ susceptibility follows
$\chi_{m_1,\max}\propto L^p$, with $p=1.99\pm0.11$, as shown in Fig.~\ref{fig:FSS}(c). This is consistent with the volume
scaling $\chi_{\max}\propto L^2$ expected at a first-order transition in two dimensions~\cite{Challa_1storder_1986}.
The $m_3$ transition at $(J_1,J_2,J_3)=(1,0.2,2.5)$ is analyzed in Fig.~\ref{fig:FSS}(b).
For each system size $L$, we define $T(L)$ by fixing the ratio of the charge-$6e$ correlation length $\xi_3$ to $L$.
We choose the reference value $\xi_3/L=0.66$ to probe the disordered phase just above the onset of charge-$6e$ quasi-long-range order.
We then fit the BKT finite-size drift~\cite{Xiao_bilayerBKT_2025,Tomita_clock_2002} to
$1/T(L)=1/T_c+\alpha/[\ln(L/L_0)]^2$. The inset gives $T_c\simeq 3.727$.
At $T_c$, fitting $m_3\propto L^{-\beta/\nu}$ yields $\beta/\nu\simeq 1/8$, in agreement with the universal BKT prediction.
Below $T_c$, the scaling exponent varies continuously with temperature, as expected for a phase with quasi-long-range order.
Fig.~\ref{fig:FSS}(d) shows the energy distribution at $(J_1,J_2,J_3)=(1,0.2,2)$
near the phase boundary between the chiral charge-$2e$ and charge-$6e$ phases.
At $L=64$, the two peaks overlap because of finite-size effects. As the system size increases to $L=128$, the distribution exhibits a clear double-peak structure, indicating a first-order phase transition~\cite{Challa_1storder_1986}.
The two peaks correspond to the coexisting chiral charge-$2e$ and charge-$6e$ phases.
The energy time series at fixed temperature shows that our replica-exchange simulations sampled both peaks.
\par A qualitative interpretation of the first-order behavior is provided by the coupling among the three otherwise independent
Potts-like sectors. At $J_2=0$, the partition function factorizes into three independent $q=3$ generalized-XY sectors, and each
color undergoes a continuous $q=3$ Potts transition. A finite positive $J_2$ locks the relative phases of the three colors and
couples their domain-wall and chirality fluctuations. In our simulations, the charge-$2e$ order in the three color sectors develops
collectively with the chirality. This coupled ordering substantially changes the free-energy landscape and can drive a discontinuous
transition. For $(J_1,J_2,J_3)=(1,0.2,2)$, the volume scaling of the susceptibility peak and the bimodal energy distribution
show that this collective transition is first order.
\par For $J_3<J_{3c}$, finite-size effects become increasingly pronounced as $J_3$ decreases. The scaling of $m_1$ is consistent
with a BKT transition. At the accessible system sizes, the data
are compatible with either a single transition or two closely spaced
transitions at which $m_1$ develops quasi-long-range order and
$\tau$ develops long-range order, respectively. Such closely spaced $U(1)$ and $Z_2$ transitions are known to occur in fully 
frustrated XY (FFXY) models~\cite{Lee_FFXY_1994,Olsson_FFXY_1995}. We therefore leave the universality class of the 
full low-$J_3$ phase boundary unresolved.


\section{Conclusions}
We have developed a microscopic theory for the emergence of
charge-$6e$ order in kagome superconductors. Sublattice interference
plays a dual role: it favors pairing at the three M points and
suppresses the bare relative-phase coupling between the PDW
components. The cubic LC--PDW coupling survives this suppression.
Consequently, even a weak loop-current interaction can favor a
chiral triple-$Q$ PDW over its nearly degenerate real counterpart.

\par The resulting phase frustration also affects the thermal
melting of the chiral PDW. Our Monte Carlo simulations reveal that,
for sufficiently large $J_3$, a weak frustrated intercomponent
coupling can drive a first-order transition from the chiral
charge-$2e$ phase to a vestigial charge-$6e$ phase, followed by a
BKT transition at a higher temperature. These results provide a
possible explanation for the $h/6e$ oscillations observed in kagome
superconductors~\cite{Ge_flux_2024}.

\section{Methods}
\setlength{\abovedisplayskip}{5pt plus 2pt minus 1pt}
\setlength{\belowdisplayskip}{5pt plus 2pt minus 1pt}
\setlength{\belowdisplayshortskip}{4pt plus 1pt minus 1pt}

\subsection{Mean-field Treatment}
We decouple $H_1$ in the spin-singlet channel with form factor
$\phi_o$ and $H_{\mathrm{LC}}$ in the current channel.
For each bond direction $a$, we retain the current mode at $\Q_a$.
The resulting interaction per primitive cell is
\begin{equation*}
 H_{\mathrm{LC}}\simeq-\frac{V_L}{4}\sum_a\bigl[\,\mathopen{:}
 \hat I_a(\Q_a)\hat I_a(-\Q_a)
 +\hat I'_a(\Q_a)\hat I'_a(-\Q_a)\mathclose{:}\,\bigr],
\end{equation*}
where
\begin{equation*}
 \hat I_a(\Q_a)=\sum_{\mathbf R}e^{-i\Q_a\cdot\mathbf R}\hat I_a(\mathbf R),
\end{equation*}
and similarly for $\hat I'_a$. Here $\sum_{\mathbf R}$ denotes
the spatial average. Since $2\Q_a$ is a reciprocal lattice vector,
$e^{\pm i\Q_a\cdot\mathbf R}=\cos(\Q_a\cdot\mathbf R)$ and
$\hat I_a(-\Q_a)=\hat I_a(\Q_a)$. For the $AB$ bonds, we have
\begingroup
\medmuskip=2mu \thickmuskip=3mu \thinmuskip=2mu
\begin{align*}
 \hat I'_1(\Q_1)
 &=\mathrm i\!\sum_{\mathbf R\sigma}\!e^{-i\Q_1\cdot\mathbf R}
 [c^\dagger_{\mathbf R,B\sigma}
 (c_{\mathbf R,A\sigma}-c_{\mathbf R+2\mathbf a_3,A\sigma})
 -\mathrm{h.c.}]\\
 &=-\mathrm i\!\sum_{\mathbf R\sigma}\!e^{-i\Q_1\cdot\mathbf R}
 [(c^\dagger_{\mathbf R,A\sigma}
 -c^\dagger_{\mathbf R+2\mathbf a_3,A\sigma})
 c_{\mathbf R,B\sigma}-\mathrm{h.c.}].
\end{align*}
The minus sign comes from reversing the direction of both bonds.
In the intercell term alone, we relabel $\mathbf R+2\mathbf a_3$
as $\mathbf R$. The Fourier phase is unchanged since
\begin{equation*}
 e^{-i\Q_1\cdot(\mathbf R-2\mathbf a_3)}
 =e^{-i\Q_1\cdot\mathbf R}e^{2i\Q_1\cdot\mathbf a_3}
 =e^{-i\Q_1\cdot\mathbf R},
\end{equation*}
where $\Q_1\cdot\mathbf a_3=0$. We thus obtain
\begin{align*}
 \hat I'_1(\Q_1)
 &=-\mathrm i\!\sum_{\mathbf R\sigma}\!e^{-i\Q_1\cdot\mathbf R}
 [c^\dagger_{\mathbf R,A\sigma}
 (c_{\mathbf R,B\sigma}-c_{\mathbf R-2\mathbf a_3,B\sigma})
 -\mathrm{h.c.}]\\
 &=-\hat I_1(\Q_1).
\end{align*}
\endgroup
By cyclic permutation, $\hat I'_a(\Q_a)=-\hat I_a(\Q_a)$
for all three directions. The two squared currents therefore
contribute equally, giving
\begin{equation*}
 H_{\mathrm{LC}}\simeq-\frac{V_L}{2}\sum_a
 \bigl[\,\mathopen{:}\hat I_a(\Q_a)^2\mathclose{:}\,\bigr].
\end{equation*}
This leaves one independent amplitude per direction,
\begin{equation*}
 L_a=-V_L\langle\hat I_a(\Q_a)\rangle
 =V_L\langle\hat I'_a(\Q_a)\rangle.
\end{equation*}
At the current-channel saddle point we use
$\mathopen{:}\hat I^2\mathclose{:}\simeq
2\langle\hat I\rangle\hat I-\langle\hat I\rangle^2$.
Setting $L_1=L_2=L_3=L$, we obtain
\begin{equation}
 H_{\mathrm{LC}}^{\mathrm{MF}}=
 L\sum_{\mathbf R,a}\cos(\Q_a\cdot\mathbf R)\hat I_a(\mathbf R)
 +\frac{3L^2}{2V_L}.
\end{equation}
For each bond type, Eq.~\eqref{eq:bondpair} couples the two
orientations with equal matrix elements $-g/2$ after factoring
out $\phi_o$. The normalized symmetric mode in
Eq.~\eqref{eq:singletmodes} thus has coupling $-g$, giving
\begin{align}
 H_1^{\mathrm{MF}}={}&-\sum_{i,\mu,\kv}
 \big[\Delta_i\Gamma_i^\mu\phi_o^\mu(\kv-\Q_i/2)
 B_\mu^\dagger(\kv,\Q_i)+\mathrm{h.c.}\big]\nonumber\\
 &+\frac{1}{g}\sum_i|\Delta_i|^2 .
 \label{eq:pairing_mf}
\end{align}
For the single-$Q$ state we take $(\Delta_1,\Delta_2,\Delta_3)
=\Delta(1,0,0)$. For the two triple-$Q$ states we write
$\Delta_i=\Delta e^{i\theta_i}$ with fixed relative phases.
We fix the global $U(1)$ phase by choosing $\Delta$ to be real.
The $2a_0\times2a_0$ supercell folds the four momenta
$\kv,\kv+\Q_1,\kv+\Q_2,\kv+\Q_3$ onto the same $\kv$ in the reduced
Brillouin zone. We use the Nambu spinor
\begin{align}
 \psi(\kv)=(&c_{\kv\uparrow},c_{\kv+\Q_1\uparrow},
 c_{\kv+\Q_2\uparrow},c_{\kv+\Q_3\uparrow},\nonumber\\
 &c^\dagger_{-\kv\downarrow},c^\dagger_{-\kv-\Q_1\downarrow},
 c^\dagger_{-\kv-\Q_2\downarrow},c^\dagger_{-\kv-\Q_3\downarrow})^{\mathsf T},
 \label{eq:folded_spinor}
\end{align}
where each entry contains the three sublattice components.
At $\mu=0$ the one-particle Hamiltonian is traceless, so
\begin{align}
 H_{\mathrm{MF}}={}&\sum_{\kv}\psi^\dagger(\kv)
 \mathcal H_{\mathrm{BdG}}(\kv)\psi(\kv)\nonumber\\
 &+\frac{1}{g}\sum_i|\Delta_i|^2+\frac{3L^2}{2V_L},
\end{align}
with the Bogoliubov--de Gennes matrix
\begin{equation}
 \mathcal H_{\mathrm{BdG}}=
 \begin{pmatrix}
 \mathcal H_L&-S\\
 -S^\dagger&-\mathcal H_L^{\mathsf T}
 \end{pmatrix}.
\end{equation}
The row and column momenta of each block follow the order of the
Nambu spinor in Eq.~\eqref{eq:folded_spinor}. For particle momenta
$\p,\p'$, the sublattice blocks are
\begin{equation}
 [\mathcal H_L]_{\p,\p'}=\delta_{\p,\p'}h(\p)+W(\p,\p').
\end{equation}
The corresponding hole block is
$-([\mathcal H_L]_{-\p',-\p})^{\mathsf T}$, where the transpose
acts on the sublattice indices.
Fourier transforming the current on the $AB$ bonds gives
\begin{equation}
 W_{AB}(\p,\p')=-2L\sin(\p'\cdot\mathbf a_3)
 e^{-i(\p-\p')\cdot\mathbf r_A}
 \label{eq:LCvertex}
\end{equation}
for $\p-\p'=\Q_1+\mathbf G$ and zero otherwise, where $\mathbf G$
is a reciprocal lattice vector. The other nonzero elements follow
by cyclic permutation and Hermitian conjugation,
$W_{BA}(\p',\p)=W_{AB}^*(\p,\p')$.
\par A pair with momentum $\mathbf P$ couples a particle row $\p$
to a hole column $\p'$ only if $\p+\p'=\mathbf G+\mathbf P$ with $\mathbf G$
a reciprocal lattice vector. Including the folding phase in the
form factor, we write
\begin{equation}
 \label{eq:folded_pairing}
 \begin{aligned}
 \Phi_o^\mu(\p,\p';\mathbf P)
 &=\phi_o^\mu(\p-\mathbf P/2)e^{-i\mathbf G\cdot\mathbf r_{\mu_2}},\\
 S^\mu(\p,\p')&=\Delta_i\Gamma_i^\mu\Phi_o^\mu(\p,\p';\Q_i).
 \end{aligned}
\end{equation}
The phase in Eq.~\eqref{eq:folded_pairing} follows from our Fourier
convention,
\begin{equation*}
 c^\dagger_{\kv,\alpha\sigma}\propto
 \sum_{\mathbf R}e^{i\kv\cdot(\mathbf R+\mathbf r_\alpha)}
 c^\dagger_{\mathbf R,\alpha\sigma}.
\end{equation*}
In Eq.~\eqref{eq:pairing_mf}, the second electron of the pair
occupies sublattice $\mu_2$ and carries momentum
$\Q_i-\p=\p'-\mathbf G$. Since $e^{-i\mathbf G\cdot\mathbf R}=1$
for every Bravais lattice vector $\mathbf R$, folding this momentum
onto $\p'$ in the Nambu basis of Eq.~\eqref{eq:folded_spinor}
leaves the sublattice phase
\begin{equation*}
 c^\dagger_{\Q_i-\p,\mu_2\downarrow}
 =e^{-i\mathbf G\cdot\mathbf r_{\mu_2}}
 c^\dagger_{\p',\mu_2\downarrow}.
\end{equation*}
\par The zero-temperature
grand potential per primitive cell is therefore
\begin{equation}
 \Omega=\sum_{\kv,n:\,E_{\kv n}<0}E_{\kv n}
 +\frac{1}{g}\sum_i|\Delta_i|^2+\frac{3L^2}{2V_L},
 \label{eq:omega_mf}
\end{equation}
where $E_{\kv n}$ are the eigenvalues of $\mathcal H_{\mathrm{BdG}}(\kv)$.
The sum covers the reduced Brillouin zone once, using a single
spin-up particle and spin-down hole block.
For each phase pattern we minimize $\Omega$ over $\Delta$ and $L$.
The unpaired reference is
$\Omega_{\mathrm N}=\min_L\Omega(\Delta=0,L)$, which allows loop currents
even without pairing.

\subsection{Hubbard-Stratonovich Transformation}
We perform the Ginzburg-Landau expansion about the normal state,
which preserves lattice translation symmetry. We therefore use
the six-component Nambu spinor
$(c_{\kv\uparrow},\bar c_{-\kv\downarrow})^{\mathsf T}$
in the original Brillouin zone, without the supercell folding
of Eq.~\eqref{eq:folded_spinor}.
\par In Eq.~\eqref{eq:bondpair}, $\mu$ and $\bar\mu$ label the
two orientations of the same bond. Exchanging the electrons
reverses both the bond direction and the relative momentum,
so $\phi_o^{\bar\mu}(-\kv)=\phi_o^\mu(\kv)$. The spin singlet
therefore selects the symmetric combination $(1,1)/\sqrt{2}$.
As in Ref.~\cite{Chen_nematic_2026}, we project the six
directed bonds onto the three singlet modes in
Eq.~\eqref{eq:singletmodes}. For the odd form factor, the action becomes
\begin{align}
 \mathcal S={}&\mathcal S_0-\int_0^{1/T}d\tau\bigg[
 g\sum_{\mathbf P,i}|\mathcal B_i(\mathbf P)|^2
 \nonumber\\
 &\hspace{8mm}+\frac{V_L}{4}\sum_{\mathbf R,a}
 \big[I_a(\mathbf R)^2+I'_a(\mathbf R)^2\big]\bigg],
 \label{eq:hsfermion}
\end{align}
where
\begin{equation}
 \mathcal S_0=\int_0^{1/T}d\tau\sum_{\kv,\sigma}
 \bar c_{\kv\sigma}[\partial_\tau+h(\kv)-\mu]c_{\kv\sigma}.
\end{equation}
Since $H_{\mathrm{LC}}$ is normal ordered, its contribution to the
action involves the squares of the Grassmann bilinears $I_a$ and
$I'_a$ obtained from $\hat I_a$ and $\hat I'_a$ by replacing
$c^\dagger,c$ with $\bar c,c$.
The projected singlet pair operators are
\begin{align}
 \mathcal B_i(\mathbf P)
 &=\sum_{\kv_1,\mu}\Gamma_i^{\mu *}
 \phi_o^{\mu *}(\kv_1-\mathbf P/2)B_\mu(\kv_1,\mathbf P)\nonumber\\
 &=\sum_{\kv_1,\mu}\Gamma_i^{\mu *}
 \Phi_o^{\mu *}(\kv_1,\kv_2;\mathbf P)
 c_{\kv_2,\mu_2\downarrow}c_{\kv_1,\mu_1\uparrow}.
 \label{eq:projectedpair}
\end{align}
For example, $\mathcal B_1$ combines the $AB$ and $BA$ terms
with equal weights $1/\sqrt{2}$.
We fold $\mathbf P-\kv_1$ to $\kv_2$ as in
Eq.~\eqref{eq:folded_pairing}. The first and second momentum
arguments of $\Phi_o^\mu$ correspond to the spin-up and spin-down
electrons, respectively. We write the action per primitive cell,
suppressing the imaginary-time arguments of all fields throughout.

\par We introduce one complex Hubbard-Stratonovich field $b_i$
for each $\mathcal B_i$ and real fields $L_a$ for the loop currents.
The resulting action is
\begin{align}
 \widetilde{\mathcal S}={}&\mathcal S_0+\int_0^{1/T}d\tau\bigg[
 \sum_{\mathbf P,i}\left(\frac{|b_i|^2}{g}
 -b_i\overline{\mathcal B}_i-\bar b_i\mathcal B_i\right)\nonumber\\
 &\hspace{10mm}+\sum_{\mathbf R,a}
 \left(\frac{L_a^2}{2V_L}+\frac{L_a}{2}
 \big(I_a-I'_a\big)\right)\bigg].
\end{align}
Since $I'_a(\Q_a)=-I_a(\Q_a)$, the coupling to this mode
reduces to $L_a I_a(\Q_a)$. Within this projection, integrating out the
auxiliary bosonic fields recovers the original fermionic action
in Eq.~\eqref{eq:hsfermion}:
\begin{equation*}
 \int \mathcal D[\bar b,b]\,\mathcal D L\,
 e^{-\widetilde{\mathcal S}}\propto e^{-\mathcal S}.
\end{equation*}
Integrating out the fermions instead gives
\begin{align}
 &\mathcal S_{\mathrm{eff}}[b,L]-\mathcal S_{\mathrm{eff}}[0,0]\nonumber\\
 &\quad=\int_0^{1/T}d\tau\bigg[
 \frac{1}{g}\sum_{\mathbf P,i}|b_i(\mathbf P)|^2
 +\frac{1}{2V_L}\sum_{\mathbf R,a}L_a^2(\mathbf R)\bigg]\nonumber\\
 &\qquad-\mathrm{Tr}\ln(\mathcal M_0^{-1}\mathcal M),
 \label{eq:hsdet}
\end{align}
where $\mathcal M$ is the inverse Nambu Green's function in the
presence of the auxiliary fields $b_i$ and $L_a$, and
$\mathcal M_0$ is its value at $b_i=L_a=0$.
To evaluate the trace, we Fourier transform to four-momentum
space, $K=(i\omega_n,\kv)$. Thus
$T\,\mathrm{Tr}\,A=\sum_K\mathrm{tr}\,A_{KK}$,
where $\mathrm{tr}$ runs over Nambu and sublattice indices.
We leave the diagonal block $KK$ implicit below.

\par The free Nambu Green's function $G=\mathcal M_0^{-1}$ is
diagonal in $K$,
\begin{equation}
 G(K)=
 \begin{pmatrix}
 \mathcal G(K)&0\\
 0&-\mathcal G^{\mathsf T}(-K)
 \end{pmatrix}
 \equiv\begin{pmatrix}G_e&0\\0&G_h\end{pmatrix}.
\end{equation}
We decompose $\mathcal M=\mathcal M_0+\delta\mathcal M_\Delta+
\delta\mathcal M_L$, with
\begin{align}
 \delta\mathcal M_\Delta
 &=\begin{pmatrix}0&S\\ S^\dagger&0\end{pmatrix},\nonumber\\
 \delta\mathcal M_L
 &=\begin{pmatrix}-W&0\\0&W^{\mathsf T}\end{pmatrix}.
\end{align}
For the fermion loops we express the fields in the directed-bond
basis. Since $\Gamma_i^\dagger\Gamma_j=\delta_{ij}$,
\begin{equation*}
 b_\mu(\mathbf P)=\sum_i\Gamma_i^\mu b_i(\mathbf P),\qquad
 \sum_\mu|b_\mu(\mathbf P)|^2=\sum_i|b_i(\mathbf P)|^2.
\end{equation*}
Equation~\eqref{eq:projectedpair} then gives
$S^\mu(\p,\p')=b_\mu(\mathbf P)\Phi_o^\mu(\p,\p';\mathbf P)$,
which reduces to Eq.~\eqref{eq:folded_pairing} at $\mathbf P=\Q_i$
for the mode in Eq.~\eqref{eq:GLmodes}.
The current matrix $W$ is given in Eq.~\eqref{eq:LCvertex}.
Both matrices act in momentum and sublattice space.
Here the fields $L_1,L_2,L_3$ on the $AB$, $BC$, and $CA$ bonds
are independent.
For Nambu momenta $\p,\p'$, the hole block is
$[W(-\p',-\p)]^{\mathsf T}=-W(\p,\p')$ because the
loop-current hopping is purely imaginary.

\begin{figure*}[t]
\centering
\includegraphics[width=.95\textwidth]{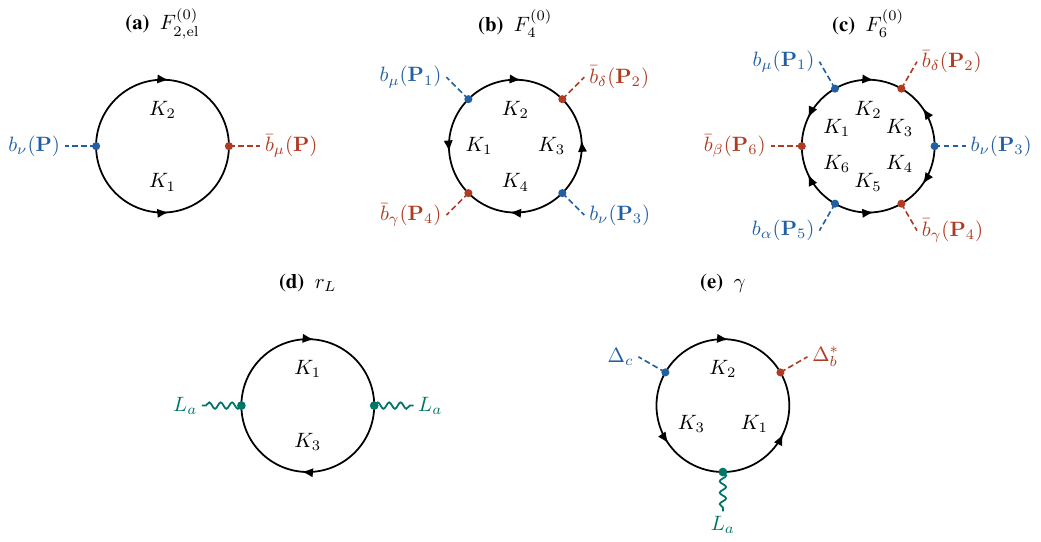}
\caption{Fermion loops in the Ginzburg-Landau expansion.
(a)--(c) Second-, fourth-, and sixth-order pairing terms
[Eqs.~\eqref{eq:hsbubble}, \eqref{eq:hsboxlines}, and \eqref{eq:hssixlines}].
(d) Loop-current bubble [Eq.~\eqref{eq:LCbubble}].
(e) One orientation of the LC--PDW triangle [Eq.~\eqref{eq:LCgamma}].
Solid lines represent electron propagators. Blue and red dashed lines
denote pair creation and annihilation, respectively. Green wavy lines
denote $L_a$.}
\label{fig:GLloops}
\end{figure*}

\par Expanding the logarithm in Eq.~\eqref{eq:hsdet}, we obtain
\begin{align}
 \mathcal S_{\mathrm{el}}
 &=-\mathrm{Tr}\ln[1+G(\delta\mathcal M_\Delta+\delta\mathcal M_L)]
 \nonumber\\
 &=\sum_{m=1}^{\infty}\frac{(-1)^m}{m}
 \mathrm{Tr}\big[(G\delta\mathcal M_\Delta+G\delta\mathcal M_L)^m\big].
 \label{eq:gltrace}
\end{align}

\par The pairing loops are shown in Fig.~\ref{fig:GLloops}(a)--(c).
We label the electron propagators by $K_j=((-1)^{j+1}i\omega_n,\kv_j)$.
Odd $j$ label spin-up electrons. For even $j$, we rewrite each
hole propagator as a spin-down electron propagator at frequency
$-i\omega_n$, with the sublattice indices interchanged and an
overall minus sign: $G_h(-K_j)=-\mathcal G^{\mathsf T}(K_j)$.
Only $K_1$ is summed independently. The second-order term is
\begin{align}
 F_{2,\mathrm{el}}^{(0)}
 &=\tfrac{T}{2}\mathrm{Tr}[(G\delta\mathcal M_\Delta)^2]\nonumber\\
 &=-\sum_{\mathbf P,\mu,\nu}\bar b_\mu(\mathbf P)b_\nu(\mathbf P)
 \sum_{K_1}\Phi_o^{\mu*}(\kv_1,\kv_2;\mathbf P)\nonumber\\
 &\quad\times\Phi_o^\nu(\kv_1,\kv_2;\mathbf P)
 \mathcal G_{\mu_1\nu_1}(K_1)\mathcal G_{\mu_2\nu_2}(K_2)\nonumber\\
 &=-\sum_{\mathbf P,\mu,\nu}\bar b_\mu(\mathbf P)
 \chi^{\mu\nu}(\mathbf P)b_\nu(\mathbf P).
 \label{eq:hsbubble}
\end{align}
The last equality follows from our Fourier convention,
\begin{equation*}
 \mathcal G_{\alpha\beta}(i\omega_n,\kv+\mathbf G)
 =e^{-i\mathbf G\cdot(\mathbf r_\alpha-\mathbf r_\beta)}
 \mathcal G_{\alpha\beta}(i\omega_n,\kv).
\end{equation*}
For $\kv_2=\mathbf P-\kv_1+\mathbf G$, the phase of the second
propagator cancels the factor
$e^{i\mathbf G\cdot(\mathbf r_{\mu_2}-\mathbf r_{\nu_2})}$ in
$\Phi_o^{\mu*}\Phi_o^\nu$, recovering the odd-channel pair
susceptibility $\chi^{\mu\nu}(\mathbf P)$.
Returning to the singlet basis and adding the quadratic term in
Eq.~\eqref{eq:hsdet}, we obtain
\begin{align}
 F_2^{(0)}
 &=\sum_{\mathbf P,i,j}\bar b_i(\mathbf P)
 \left[\frac{\delta_{ij}}{g}-\Gamma_i^\dagger\chi(\mathbf P)\Gamma_j\right]
 b_j(\mathbf P)\nonumber\\
 &\simeq\sum_{i,\q}|\Delta_i(\q)|^2
 \left[\frac{1}{g}-\Gamma_i^\dagger
 \chi(\Q_i+\q)\Gamma_i\right].
 \label{eq:hskernel}
\end{align}

The second line retains the leading mode near each M point
as in Eq.~\eqref{eq:GLmodes}.

\par In the directed-bond basis, the fourth-order term is
\begin{align}
 F_4^{(0)}={}&\tfrac{T}{4}\mathrm{Tr}[(G\delta\mathcal M_\Delta)^4]
 \nonumber\\
 ={}&\tfrac12\sum_{\mathbf P_1,\ldots,\mathbf P_4}'
 b_\mu(\mathbf P_1)\bar b_\delta(\mathbf P_2)
 b_\nu(\mathbf P_3)\bar b_\gamma(\mathbf P_4)
 \nonumber\\
 &\qquad\times\Pi_{\mu\delta\nu\gamma}(\mathbf P_1,\ldots,\mathbf P_4),
 \label{eq:hsbox}
\end{align}
where repeated bond indices are summed. In Fig.~\ref{fig:GLloops}(b),
the top line $K_2$ connects the pair $(\kv_1,\kv_2)$ on the left
to $(\kv_3,\kv_2)$ on the right. Folding $\mathbf P_1-\kv_1$
into the first Brillouin zone gives $\kv_2$, with
$\mathbf G=\kv_1+\kv_2-\mathbf P_1$ in Eq.~\eqref{eq:folded_pairing}.
Similarly, $\mathbf P_2-\kv_2$ folds to $\kv_3$ and
$\mathbf P_3-\kv_3$ to $\kv_4$. The prime in Eq.~\eqref{eq:hsbox}
requires $\mathbf P_4-\kv_4$ to fold back to $\kv_1$, closing
the loop. The kernel is
\begin{align}
 \Pi_{\mu\delta\nu\gamma}
 ={}&\sum_{K_1}\Phi_o^\mu(\kv_1,\kv_2;\mathbf P_1)
 \mathcal G_{\delta_2\mu_2}(K_2)\nonumber\\
 &\times\Phi_o^{\delta *}(\kv_3,\kv_2;\mathbf P_2)
 \mathcal G_{\delta_1\nu_1}(K_3)\nonumber\\
 &\times\Phi_o^\nu(\kv_3,\kv_4;\mathbf P_3)
 \mathcal G_{\gamma_2\nu_2}(K_4)\nonumber\\
 &\times\Phi_o^{\gamma *}(\kv_1,\kv_4;\mathbf P_4)
 \mathcal G_{\gamma_1\mu_1}(K_1).
 \label{eq:hsboxlines}
\end{align}
For $\mathbf P_1=\mathbf P_3=\Q_i$ and $\mathbf P_2=\mathbf P_4=\Q_j$,
$2(\Q_i-\Q_j)$ is a reciprocal lattice vector, allowing
the term $\Delta_i^2\Delta_j^{*2}$.

\par The sixth-order term is
\begin{align}
 F_6^{(0)}={}&\tfrac{T}{6}\mathrm{Tr}[(G\delta\mathcal M_\Delta)^6]
 \nonumber\\
 ={}&-\tfrac13\sum_{\mathbf P_1,\ldots,\mathbf P_6}'
 b_\mu(\mathbf P_1)\bar b_\delta(\mathbf P_2)
 b_\nu(\mathbf P_3)\bar b_\gamma(\mathbf P_4)\nonumber\\
 &\quad\times b_\alpha(\mathbf P_5)\bar b_\beta(\mathbf P_6)
 \Pi_{\mu\delta\nu\gamma\alpha\beta}(\mathbf P_1,\ldots,\mathbf P_6),
 \label{eq:hssix}
\end{align}
with the same momentum convention. The kernel is
\begin{align}
 \Pi_{\mu\delta\nu\gamma\alpha\beta}
 ={}&\sum_{K_1}\Phi_o^\mu(\kv_1,\kv_2;\mathbf P_1)
 \mathcal G_{\delta_2\mu_2}(K_2)\nonumber\\
 &\times\Phi_o^{\delta *}(\kv_3,\kv_2;\mathbf P_2)
 \mathcal G_{\delta_1\nu_1}(K_3)\nonumber\\
 &\times\Phi_o^\nu(\kv_3,\kv_4;\mathbf P_3)
 \mathcal G_{\gamma_2\nu_2}(K_4)\nonumber\\
 &\times\Phi_o^{\gamma *}(\kv_5,\kv_4;\mathbf P_4)
 \mathcal G_{\gamma_1\alpha_1}(K_5)\nonumber\\
 &\times\Phi_o^\alpha(\kv_5,\kv_6;\mathbf P_5)
 \mathcal G_{\beta_2\alpha_2}(K_6)\nonumber\\
 &\times\Phi_o^{\beta *}(\kv_1,\kv_6;\mathbf P_6)
 \mathcal G_{\beta_1\mu_1}(K_1).
 \label{eq:hssixlines}
\end{align}
The two diagonal blocks in the Nambu trace give equal
contributions. The lines $K_2$, $K_4$, and $K_6$ together give
the factor $(-1)^3$ in Eq.~\eqref{eq:hssix}.
In both loops the relative momentum in Eq.~\eqref{eq:folded_pairing}
is $\p-\mathbf P/2=(\p-\p'+\mathbf G)/2$. Omitting $\mathbf G/2$
can change the form factor.

\subsection{Loop-Current Contribution to the Relative-Phase Coupling}
To obtain the local coefficients $r_L$ and $\gamma$, we set
the external momenta relative to the M points to zero in
Eq.~\eqref{eq:GLmodes}. Combining the current term in
Eq.~\eqref{eq:hsdet} with the second-order term in
Eq.~\eqref{eq:gltrace}, we obtain
\begin{align}
 F_L&=\frac{1}{2V_L}\sum_a L_a^2
 +\frac{T}{2}\mathrm{Tr}[(G\delta\mathcal M_L)^2]\nonumber\\
 &=\frac{1}{2V_L}\sum_a L_a^2
 +\frac12\sum_K\mathrm{tr}\big[(G_e W)^2+(G_h W)^2\big]
 \nonumber\\
 &=\frac{r_L}{2}\sum_a L_a^2 .
 \label{eq:LCmass}
\end{align}
Momentum conservation excludes $L_aL_b$ for $a\ne b$, and
threefold symmetry makes $r_L$ independent of $a$.
For a cyclic permutation $(a,b,c)$ of $(1,2,3)$, we fold
$\kv_1-\Q_b+\Q_c$ into the first Brillouin zone to obtain $\kv_3$.
Since $\Q_b-\Q_c=\Q_a+2\Q_b$, the current vertex connects these
momenta through $L_a$. We use the full difference $\kv_1-\kv_3$
in Eq.~\eqref{eq:LCvertex}.
Each wavy line in Fig.~\ref{fig:GLloops}(d) contributes one factor
of $L_a$. Combining the equal electron and hole contributions,
we obtain the quadratic
term for this mode:
\begin{align}
 \frac{r_L}{2}L_a^2={}&\frac{L_a^2}{2V_L}\nonumber\\
 &+\sum_{K_1,\mu,\nu}W_{\mu_1\mu_2}(\kv_1,\kv_3)
 \mathcal G_{\mu_2\nu_1}(K_3)\nonumber\\
 &\quad\times W_{\nu_1\nu_2}(\kv_3,\kv_1)
 \mathcal G_{\nu_2\mu_1}(K_1).
 \label{eq:LCbubble}
\end{align}
Here $\kv_1$ spans the original Brillouin zone, and $\mu$ and $\nu$
label the directed bonds at the two current vertices.

\par At third order in Eq.~\eqref{eq:gltrace}, cyclicity of the
trace makes the three positions of the current vertex equivalent,
canceling the factor of $1/3$. Thus
\begin{align}
 F_{\mathrm{LC\text{-}PDW}}
 &=-T\,\mathrm{Tr}\big[G\delta\mathcal M_L(G\delta\mathcal M_\Delta)^2\big]
 \nonumber\\
 &=\sum_K\mathrm{tr}\big[G_e W G_e S G_h S^\dagger
 \nonumber\\
 &\hspace{22mm}+G_e S G_h W G_h S^\dagger\big]\nonumber\\
 &=\gamma\sum_{\mathrm{cyc}}L_a\,\mathrm{Im}(\Delta_b^*\Delta_c).
 \label{eq:LCtriangle}
\end{align}
By spin-singlet symmetry, inserting the current vertex $W$ on
either electron line gives the same contribution. In Fig.~\ref{fig:GLloops}(e),
$W(\kv_1,\kv_3)$ scatters the spin-up electron from $\kv_3$
to $\kv_1$. The two pairs share the spin-down line $K_2$:
both $\Q_b-\kv_1$ and $\Q_c-\kv_3$ fold
onto $\kv_2$. Using $G_h(K)=-\mathcal G^{\mathsf T}(-K)$
and adding the two orientations of the triangle, we obtain
the coefficient of $\mathrm{Im}(\Delta_b^*\Delta_c)$:
\begin{align}
 \gamma L_a={}&4\,\mathrm{Im}\sum_{K_1,\mu,\nu,\delta}
 \Gamma_b^{\mu *}\Gamma_c^\nu\,\mathcal G_{\mu_2\nu_2}(K_2)\nonumber\\
 &\times\Phi_o^{\mu *}(\kv_1,\kv_2;\Q_b)
 \Phi_o^\nu(\kv_3,\kv_2;\Q_c)\nonumber\\
 &\times\mathcal G_{\mu_1\delta_1}(K_1)W_{\delta_1\delta_2}(\kv_1,\kv_3)
 \mathcal G_{\delta_2\nu_1}(K_3).
 \label{eq:LCgamma}
\end{align}
Here $\mu$ and $\nu$ label the two pairing bonds, and $\delta$
labels the current bond.

\par For $r_L>0$ and no pre-existing current order, completing
the square in Eq.~\eqref{eq:GLlc} gives the induced fields
\begin{equation}
 L_a=-\frac{\gamma}{r_L}\mathrm{Im}(\Delta_b^*\Delta_c)
 \label{eq:induced4}
\end{equation}
to leading order and the energy shift in Eq.~\eqref{eq:GLshift}.
Since $L_a$ is of order $|\Delta|^2$, higher-order couplings
involving the currents first affect the pairing free energy at
sixth order or higher at the saddle point. We neglect fluctuations
beyond this Gaussian approximation. Using
\begin{equation*}
 4\big[\mathrm{Im}(\Delta_b^*\Delta_c)\big]^2
 =2|\Delta_b|^2|\Delta_c|^2-(\Delta_b^2\Delta_c^{*2}+\mathrm{c.c.}),
\end{equation*}
we obtain, in the convention of Eq.~\eqref{eq:GLpair},
\begin{align}
 \beta_1&=\beta_1^{(0)},\qquad
 \beta_2=\beta_2^{(0)}-\frac{\gamma^2}{2r_L},\nonumber\\
 \beta_3&=\beta_3^{(0)}+\frac{\gamma^2}{2r_L}.
 \label{eq:betalc}
\end{align}
For the two equal-amplitude states in Fig.~\ref{fig:MF},
\begin{equation}
 F_{4,\mathrm{chiral}}-F_{4,\mathrm{real}}
 =-\frac{9}{4}\beta_3\Delta^4 .
\end{equation}

\subsection{Calculation of the Coefficients}
We measure energies and temperatures in units of the hopping
amplitude ($t=k_B=1$) unless physical units are given explicitly.
For both the pairing and loop-current terms, we project each
normal propagator onto the upper dispersive band as in
Eq.~\eqref{eq:chi_projected},
\begin{equation}
 \mathcal G_{\mu_1\nu_1}(i\omega_n,\p)
 \simeq\frac{\bra{\mu_1}P_\p\ket{\nu_1}}
 {i\omega_n-\epsilon_\p},\qquad
 P_\p=\ket{u(\p)}\bra{u(\p)} .
\end{equation}
At an M point, $P_\p$ projects onto a single sublattice. For example,
if $\kv_1=\mathbf M_B$ and $\mathbf P=\mathbf M_A$, the two electrons are
on $B$ and $C$, respectively, selecting $\mu=\nu=BC$ for this
ordering of the momenta. Interchanging the electrons selects $CB$.
For the local terms we set $\mathbf P=\Q_i$ and write
$\Delta_i\equiv\Delta_i(\mathbf 0)$. Equation~\eqref{eq:hskernel}
then gives
\begin{equation}
 F_2^{(0)}=\left(\frac{1}{g}-\lambda\right)\sum_i|\Delta_i|^2,
 \qquad \lambda=\Gamma_i^\dagger\chi(\Q_i)\Gamma_i .
\end{equation}
Thus $\alpha=\lambda-1/g$, where $\lambda$ is independent of $i$.
At $\mu=0$ we find
$\lambda\simeq 0.0507\ln(1/T)+0.0462$ for $T\ll 1$.

\par In the sublattice-diagonal limit, the four propagators
in Eq.~\eqref{eq:hsboxlines} require
\begin{equation*}
 \mu_2=\delta_2,\quad \delta_1=\nu_1,\quad
 \nu_2=\gamma_2,\quad \gamma_1=\mu_1 .
\end{equation*}
For $\mu=AB$ the allowed sequences are
\begin{center}
\begin{tabular}{cccc}
  \hline
  $\mu$ & $\delta$ & $\nu$ & $\gamma$ \\
  \hline
  AB & AB & AB & AB \\
  AB & AB & AC & AC \\
  AB & CB & CB & AB \\
  \hline
\end{tabular}
\end{center}
These sequences yield $|\Delta_i|^4$ and $|\Delta_i|^2|\Delta_j|^2$.
The term $\Delta_i^2\Delta_j^{*2}$ for $i\ne j$ requires sublattice
mixing away from the M points and is subleading. We obtain
\begin{align}
 F_4^{(0)}={}&\frac{\beta_1^{(0)}}{4}\sum_i|\Delta_i|^4
 +\frac{\beta_2^{(0)}}{4}\sum_{i\ne j}|\Delta_i|^2|\Delta_j|^2
 \nonumber\\
 &+\frac{\beta_3^{(0)}}{4}\sum_{\mathrm{cyc}}
 (\Delta_b^2\Delta_c^{*2}+\mathrm{c.c.}),
 \label{eq:quarticbare}
\end{align}
where the sum is over cyclic permutations of $(a,b,c)=(1,2,3)$.
For $\mu=0$ and $T\ll 1$ the projected loops yield
\begin{align}
 (\beta_1^{(0)},\beta_2^{(0)})
 &\simeq \frac{10^{-3}}{T^2}(3.60,4.17),\nonumber\\
 \beta_3^{(0)}&\simeq -0.00214\ln(1/T)+0.00412.
\end{align}
Thus the bare phase coupling is negative and parametrically smaller
than the two density couplings at low $T$.

\par In the same sublattice-diagonal limit, Eq.~\eqref{eq:LCbubble}
requires $\mu_2=\nu_1$ and $\nu_2=\mu_1$, so the two current
vertices have opposite bond orientations. In Eq.~\eqref{eq:LCgamma},
the two pairing bonds share a sublattice, $\mu_2=\nu_2$, and the
current bond is $\delta=(\mu_1,\nu_1)$.

\par The three vertices in Fig.~\ref{fig:GLloops}(e) impose the
momentum constraints
\begin{align*}
 \Delta_b^*:\quad &\kv_1+\kv_2=\Q_b+\mathbf G_1,\\
 \Delta_c:\quad &\kv_3+\kv_2=\Q_c+\mathbf G_2,\\
 L_a:\quad &\kv_1-\kv_3=\Q_a+\mathbf G_3,
\end{align*}
where the $\mathbf G_i$ are reciprocal lattice vectors.
Subtracting the last two equations from the first eliminates
all three internal momenta. Adding the reciprocal lattice vector
$2\Q_a$ gives
\begin{equation*}
 \Q_a+\Q_b-\Q_c=2\Q_a-\mathbf G_1+\mathbf G_2+\mathbf G_3
 \equiv\mathbf G.
\end{equation*}
For the three M points, this requires $a$, $b$, and $c$ to be
distinct. Equation~\eqref{eq:LCgamma} already combines the two
orientations related by exchanging $b$ and $c$. By threefold
rotational symmetry, it suffices to list the bond indices for
$(a,b,c)=(1,2,3)$:
\begin{center}
\setlength{\tabcolsep}{4pt}
\begin{tabular}{cccccc}
  \hline
  & \multicolumn{2}{c}{Bubble ($r_L$)}
  & \multicolumn{3}{c}{Triangle ($\gamma$)} \\
  \cline{2-6}
  $(a,b,c)$ & $W(\kv_1,\kv_3)$ & $W(\kv_3,\kv_1)$
  & $W(\kv_1,\kv_3)$ & $\mu$ & $\nu$ \\
  \hline
  $(1,2,3)$ & AB & BA & BA & BC & AC \\
  \hline
\end{tabular}
\end{center}
The bubble also includes the reverse ordering of the two vertices.
For $\mu=BC$ and $\nu=AC$, the triangle contains
\begin{equation*}
 \mathcal G_{BB}(K_1)W_{BA}(\kv_1,\kv_3)
 \mathcal G_{AA}(K_3)\mathcal G_{CC}(K_2).
\end{equation*}
All three propagators can be diagonal near $\mathbf M_B$,
$\mathbf M_A$ and $\mathbf M_C$, respectively. The triangle thus
contributes to $\gamma$ in the sublattice-diagonal limit.

\par At $\mu=0$, fits over $10^{-5}\leq T\leq10^{-3}$ give
\begin{align}
 r_L&\simeq \frac{1}{V_L}-0.20713\ln^2(1/T)-1.24145,\nonumber\\
 \gamma&\simeq 0.037838\ln^2(1/T).
 \label{eq:LCfits}
\end{align}

\par To compare with experiment, we take $t=0.45\,\mathrm{eV}$ and
set $T$ to the onset temperature of ring device s1
($3.9\,\mathrm K$)~\cite{Ge_flux_2024}. For $V_L=0.06$, we obtain
$r_L=4.697$ and $\gamma=1.959$ by direct integration. The
loop-current correction shifts the phase coupling from
$\beta_3^{(0)}=-0.01127$ to $\beta_3=+0.3971$, reversing
the phase preference.

\par We next evaluate the sixth-order term in Eq.~\eqref{eq:hssix}.
With the first bond fixed to $AB$, the same sublattice selection
rule gives the following sequences:
\begin{center}
\begin{tabular}{cccccc}
  \hline
  $\mu$ & $\delta$ & $\nu$ & $\gamma$ & $\alpha$ & $\beta$ \\
  \hline
  AB & CB & CA & BA & BC & AC \\
  AB & CB & CA & CA & CB & AB \\
  AB & AB & AB & AB & AB & AB \\
  AB & AB & AB & AB & AC & AC \\
  AB & AB & AB & CB & CB & AB \\
  AB & CB & CB & AB & AB & AB \\
  AB & CB & CB & AB & AC & AC \\
  AB & CB & CB & CB & CB & AB \\
  AB & AB & AC & AC & AB & AB \\
  AB & AB & AC & AC & AC & AC \\
  AB & AB & AC & BC & BC & AC \\
  \hline
\end{tabular}
\end{center}
In the sublattice-diagonal limit, only phase-independent
sixth-order terms survive. We obtain
\begin{align}
 F_6^{(0)}\simeq{}&\frac{\zeta_1^{(0)}}{12}\sum_i|\Delta_i|^6
 +\zeta_2^{(0)}|\Delta_1\Delta_2\Delta_3|^2 \nonumber\\
 &+\frac{\zeta_3^{(0)}}{4}\sum_{i\ne j}|\Delta_i|^4|\Delta_j|^2 .
 \label{eq:glsix}
\end{align}
At $\mu=0$ and $T\ll 1$, we find
\begin{equation}
 (\zeta_1^{(0)},\zeta_2^{(0)},\zeta_3^{(0)})
 \simeq -\frac{10^{-4}}{T^4}(2.09,4.22,2.38).
\end{equation}

\par All three sixth-order coefficients are negative, so the
pairing free energy truncated at sixth order is unbounded from
below. We therefore extend the expansion to eighth order.
The calculation follows the same steps as at sixth order, and
we omit the details. Retaining the leading terms allowed by
the same sublattice selection rule, we obtain
\begin{equation}
 \begin{aligned}
 &F_8^{(0)}\simeq\eta_1\sum_i|\Delta_i|^8
 +\eta_2\sum_{i\ne j}|\Delta_i|^6|\Delta_j|^2\\
 &\quad+\eta_3\sum_{i<j}|\Delta_i|^4|\Delta_j|^4
 +\eta_4|\Delta_1\Delta_2\Delta_3|^2\sum_i|\Delta_i|^2 .
 \end{aligned}
 \label{eq:gleight}
\end{equation}
At $\mu=0$ and $T\ll1$, we find
\begin{equation}
 (\eta_1,\eta_2,\eta_3,\eta_4)
 \simeq\frac{10^{-6}}{T^6}(0.4707,2.094,3.265,28.05).
 \label{eq:etaeight}
\end{equation}
All four coefficients are positive. Thus $F_8^{(0)}$ stabilizes
the truncated pairing free energy for any relative amplitudes
of the three PDW components.

\par For a single PDW component the induced fields in
Eq.~\eqref{eq:induced4} vanish. The negative $\zeta_1^{(0)}$
lowers the energy in proportion to $|\Delta_i^3|^2$. Establishing
a separate charge-$6e$ transition requires an analysis of phase
correlations.

\subsection{Comparison with the Projected BdG Free Energy}
\begin{figure}[!htbp]
\centering
\includegraphics[width=\linewidth]{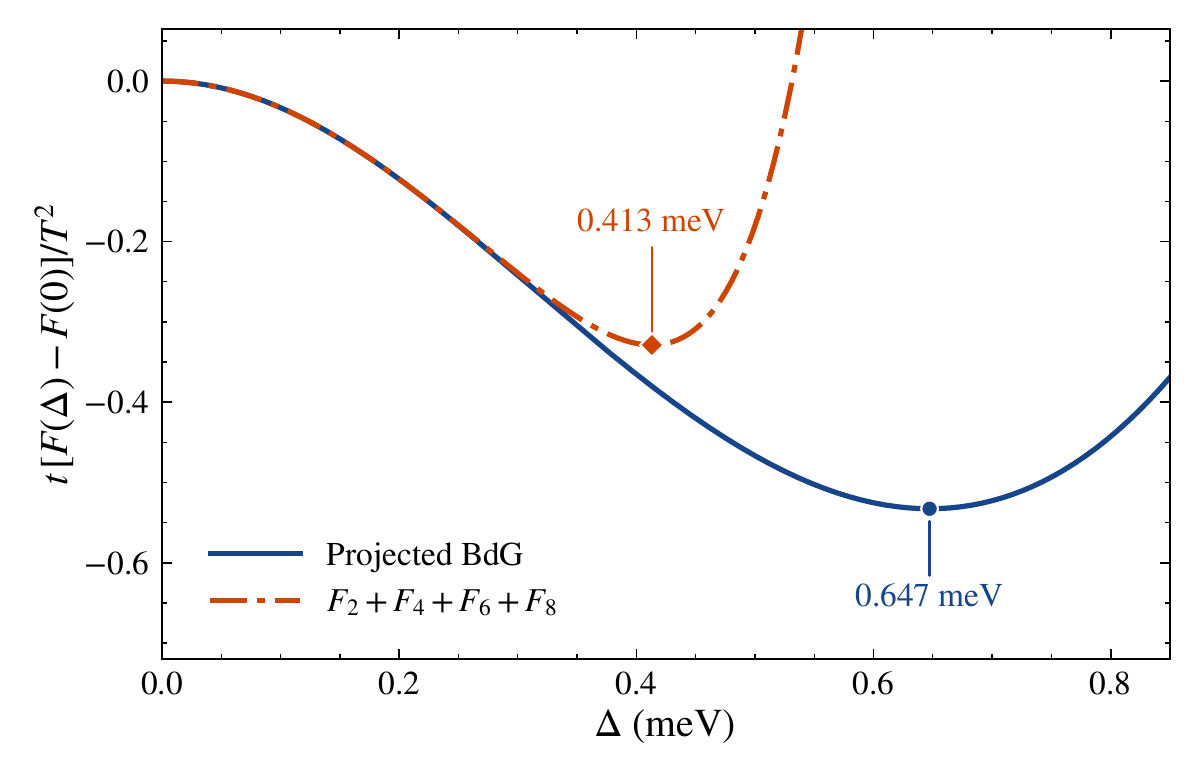}
\caption{Free energy per primitive cell for the chiral triple-$Q$ state
at $T=2.0\,\mathrm K$ and $V_L=0.06t$. The solid curve shows the
projected BdG free energy minimized over $L$ at each $\Delta$.
The dash-dotted curve shows its expansion through eighth order in
$\Delta$. The symbols mark the minima.}
\label{fig:GL}
\end{figure}

For both curves in Fig.~\ref{fig:GL}, we retain only the upper
dispersive band of the normal-state Hamiltonian $h(\kv)$.
We fix $g$ by matching the mean-field
transition temperature to the measured onset temperature of ring
device s1~\cite{Ge_flux_2024}. For each fixed PDW amplitude
$\Delta$, we minimize the projected BdG free energy with respect
to $L$. We then expand the resulting free energy in powers of
$\Delta$ up to eighth order.

\par The eighth-order term remains positive in the presence of
induced loop currents. The eighth-order expansion yields a stable
minimum but underestimates the equilibrium PDW amplitude.

\section{Acknowledgments}
This work was supported by the Innovation Program 
for Quantum Science and Technology (Grant No. 2021ZD0301904).

\let\originalbibfont\bibfont
\renewcommand{\bibfont}{\originalbibfont\linespread{0.97}\selectfont}
\bibliography{kagome.bib}

\end{document}